\documentclass[twoside,twocolumn,9pt]{article}
\usepackage{extsizes}
\usepackage[super,sort&compress,comma]{natbib} 
\usepackage[version=3]{mhchem}
\usepackage[left=1.5cm, right=1.5cm, top=1.785cm, bottom=2.0cm]{geometry}
\usepackage{balance}
\usepackage{mathptmx}
\usepackage{sectsty}
\usepackage{graphicx} 
\usepackage{lastpage}
\usepackage[format=plain,justification=justified,singlelinecheck=false,font={stretch=1.125,small,sf},labelfont=bf,labelsep=space]{caption}
\usepackage{float}
\usepackage{fancyhdr}
\usepackage{fnpos}
\usepackage[english]{babel}
\addto{\captionsenglish}{%
  
}
\usepackage{array}
\usepackage{droidsans}
\usepackage{charter}
\usepackage[T1]{fontenc}
\usepackage[usenames,dvipsnames]{xcolor}
\usepackage{setspace}
\usepackage[compact]{titlesec}
\usepackage{hyperref}
\usepackage{epstopdf}%This line makes .eps figures into .pdf - please comment out if not required.

\definecolor{cream}{RGB}{222,217,201}

\usepackage{amsmath}
\usepackage{braket}
\usepackage{booktabs}
\usepackage{siunitx}
\usepackage{multirow}
\usepackage{placeins}                % \FloatBarrier before the references
\begin{document}

\pagestyle{fancy}
\thispagestyle{plain}
\fancypagestyle{plain}{
%%%HEADER%%%
\renewcommand{\headrulewidth}{0pt}
}
%%%END OF HEADER%%%

%%%PAGE SETUP - Please do not change any commands within this section%%%
\makeFNbottom
\makeatletter
\renewcommand\LARGE{\@setfontsize\LARGE{15pt}{17}}
\renewcommand\Large{\@setfontsize\Large{12pt}{14}}
\renewcommand\large{\@setfontsize\large{10pt}{12}}
\renewcommand\footnotesize{\@setfontsize\footnotesize{7pt}{10}}
\makeatother

\renewcommand{\thefootnote}{\fnsymbol{footnote}}
\renewcommand\footnoterule{\vspace*{1pt}% 
\color{cream}\hrule width 3.5in height 0.4pt \color{black}\vspace*{5pt}} 
\setcounter{secnumdepth}{5}

\makeatletter 
\renewcommand\@biblabel[1]{#1}            
\renewcommand\@makefntext[1]% 
{\noindent\makebox[0pt][r]{\@thefnmark\,}#1}
\makeatother 
\renewcommand{\figurename}{\small{Fig.}~}
\sectionfont{\sffamily\Large}
\subsectionfont{\normalsize}
\subsubsectionfont{\bf}
\setstretch{1.125} %In particular, please do not alter this line.
\setlength{\skip\footins}{0.8cm}
\setlength{\footnotesep}{0.25cm}
\setlength{\jot}{10pt}
\titlespacing*{\section}{0pt}{4pt}{4pt}
\titlespacing*{\subsection}{0pt}{15pt}{1pt}
%%%END OF PAGE SETUP%%%

%%%FOOTER%%%
\fancyfoot{}
\fancyfoot[LO,RE]{\vspace{-7.1pt}\includegraphics[height=9pt]{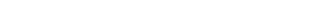}}
\fancyfoot[CO]{\vspace{-7.1pt}\hspace{11.9cm}\includegraphics{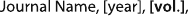}}
\fancyfoot[CE]{\vspace{-7.2pt}\hspace{-13.2cm}\includegraphics{head_foot/RF}}
\fancyfoot[RO]{\footnotesize{\sffamily{1--\pageref{LastPage} ~\textbar  \hspace{2pt}\thepage}}}
\fancyfoot[LE]{\footnotesize{\sffamily{\thepage~\textbar\hspace{4.65cm} 1--\pageref{LastPage}}}}
\fancyhead{}
\renewcommand{\headrulewidth}{0pt} 
\renewcommand{\footrulewidth}{0pt}
\setlength{\arrayrulewidth}{1pt}
\setlength{\columnsep}{6.5mm}
\setlength\bibsep{1pt}
%%%END OF FOOTER%%%

%%%FIGURE SETUP - please do not change any commands within this section%%%
\makeatletter 
\newlength{\figrulesep} 
\setlength{\figrulesep}{0.5\textfloatsep} 

\newcommand{\topfigrule}{\vspace*{-1pt}% 
\noindent{\color{cream}\rule[-\figrulesep]{\columnwidth}{1.5pt}} }

\newcommand{\botfigrule}{\vspace*{-2pt}% 
\noindent{\color{cream}\rule[\figrulesep]{\columnwidth}{1.5pt}} }

\newcommand{\dblfigrule}{\vspace*{-1pt}% 
\noindent{\color{cream}\rule[-\figrulesep]{\textwidth}{1.5pt}} }

\makeatother
%%%END OF FIGURE SETUP%%%

%%%TITLE, AUTHORS AND ABSTRACT%%%
\twocolumn[
  \begin{@twocolumnfalse}
{\includegraphics[height=30pt]{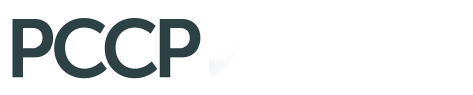}\hfill\raisebox{0pt}[0pt][0pt]{\includegraphics[height=55pt]{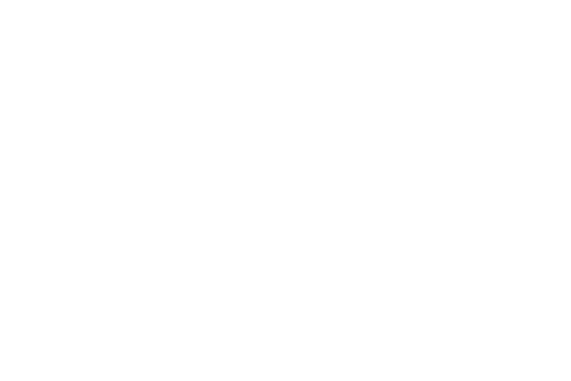}}\\[1ex]
\includegraphics[width=18.5cm]{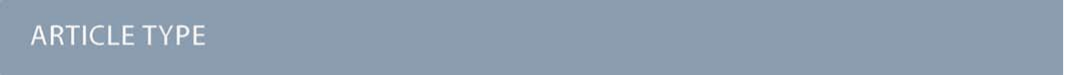}}\par
\vspace{1em}
\sffamily
\begin{tabular}{m{4.5cm} p{13.5cm} }

\includegraphics{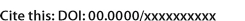} & \noindent\LARGE{\textbf{Molecular Polarizabilities and Raman Activities in Optical Cavities from Linear-Response Coupled-Cluster Theory$^\dag$}} \\
\vspace{0.3cm} & \vspace{0.3cm} \\

 & \noindent\large{Szabolcs G\'oger,$^{\ast}$\textit{$^{a}$} Laurenz Monzel,\textit{$^{a}$} and Stella Stopkowicz$^{\ast}$\textit{$^{a,b}$}} \\

\includegraphics{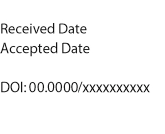} & \noindent\normalsize{We extend linear-response coupled-cluster theory to molecules coupled to polarized and unpolarized optical cavities, enabling the analytic calculation of frequency-dependent dipole--dipole polarizabilities including electron and electron--photon correlation. Polaritonic states appear as poles of the dynamic polarizability: Rabi splittings can be read off from their positions and transition strengths from their residues. Off resonance, the dipole self-energy contracts the electron density and lowers the polarizability, an effect partly offset by electron--photon correlation. The reduction is strongest along the cavity polarization, which renders the polarizability anisotropy tunable. In the static limit, these changes alter the Raman activities of diatomic \ce{N_2}, \ce{HF} and \ce{CO} molecules only slightly. Tuning the cavity close to the laser, however, brings the photon-like polariton into pre-resonance with the laser and markedly enhances the Raman activities, without any electronic resonance of the bare molecule.} \\

\end{tabular}

 \end{@twocolumnfalse} \vspace{0.6cm}

  ]
%%%END OF TITLE, AUTHORS AND ABSTRACT%%%

%%%FONT SETUP - please do not change any commands within this section
\renewcommand*\rmdefault{bch}\normalfont\upshape
\rmfamily
\section*{}
\vspace{-1cm}

%%%FOOTNOTES%%%

\footnotetext{\textit{$^{a}$~Saarland University, Department of Chemistry, Physical and Theoretical Chemistry, 66123 Saarbr\"ucken, Germany.}}
\footnotetext{\textit{$^{b}$~Hylleraas Centre for Quantum Molecular Sciences, Department of Chemistry, University of Oslo, N-0315 Oslo, Norway.}}
\footnotetext{\textit{$^{*}$~Corresponding authors: S. G. szabolcs.goger@uni-saarland.de; S. S. stella.stopkowicz@uni-saarland.de}}
\footnotetext{\dag~Electronic supplementary information (ESI) available: Intermediates required for the response of the \textsc{QED} lambda equations; analytical fit of the \ce{CO} dynamic polarizability; static polarizability of \ce{H2O} with the dipole self-energy only; Raman activities for further cavity frequencies and coupling strengths. See DOI: 10.1039/cXCP00000x/ . }

%%%END OF FOOTNOTES%%%

%%%MAIN TEXT%%%%
\section{Introduction}

Theories of light--matter interactions are central to understanding many processes in physics, chemistry, and materials science. Classical electrodynamics described the absorption and emission of light by charged particles. Combining Maxwell's equations with molecular quantum mechanics leads to a semi-classical theory that is widely used in photophysics and photochemistry. However, phenomena such as retarded van der Waals forces, coherent molecular control with quantum light, and strong light--matter coupling in optical cavities and superconducting circuits require a fully quantized description of matter, the field, and their interaction.\cite{CohenTannoudji_api,SalamBook,RubioChemRev,Reza}

In particular, cavity quantum electrodynamics (\textsc{QED}) describes how atoms and molecules interact with quantized electromagnetic (\textsc{EM}) fields confined in a cavity. The eigenstates of strongly coupled light--matter systems, called polaritons, have properties different from those of their uncoupled constituents, enabling %novel applications via 
a direct, non-invasive control of material properties. Experimental studies have reported that chemical reactivity,\cite{EbbesenVibronicReac,EbbesenVibrReac2} intermolecular energy transfer,\cite{EbbesenEnergyTransfer,EnergyTransfer} ground- and excited-state properties,\cite{thomas2021large,stranius2018selective} and photochemical behavior\cite{munkhbat2018suppression,zeng2023control,hutchison2012} can be altered using cavities. The reproducibility of some of these observations, particularly cavity-modified ground-state reactivity, is still debated.\cite{imperatore2021} Polaritons formed from molecules have also enabled room-temperature Bose--Einstein condensation,\cite{plumhof2014} all-optical polariton transistors,\cite{zasedatelev2019} and single-photon nonlinearities,\cite{zasedatelev2021} and have been proposed as a basis for quantum batteries.\cite{quach2022}

In the ground state, the cavity alters the charge density;\cite{riso2022} in excited states, polariton formation modifies optical spectra and transition multipole moments.
Introducing molecules into optical cavities can also break the equivalence of the Cartesian directions,\cite{castagnola2024polaritonic,monzel2026polaritonic_unpol} giving rise to anisotropic intermolecular interactions and mesoscopic structures.\cite{cao2025cavity,haugland2021intermolecular,philbin2023} Moreover, cavity coupling has also been proposed to affect the structure and properties of van der Waals materials.\cite{liu2025modifying,hassan2026modifyingvanderwaals} Response functions, in particular, the polarizability, play a key role in understanding these changes. The effects of quantum-electrodynamical coupling on ground-state polarizabilities have recently been investigated at both the Hartree--Fock and density functional response levels of theory under electronic\cite{QEDHF_pol,DePrinceQEDHF} as well as vibrational strong coupling conditions.\cite{schnappinger2025molecular}

In this work, we describe the extension of the linear-response coupled-cluster (\textsc{LRCC}) method to model \textsc{QED} effects through the Pauli--Fierz Hamiltonian. To our knowledge, polarizabilities of molecules in cavities at the coupled-cluster level have so far only been obtained by finite-difference schemes,\cite{zalialiutdinov2026fci} while analytic response treatments of molecules in cavities have been limited to the mean-field \textsc{QED--HF} and \textsc{QED} density-functional theories.\cite{flick2019,QEDHF_pol,DePrinceQEDHF,yuwono2026dynamic} The \textsc{QED--LRCC} method presented here provides static and frequency-dependent polarizabilities analytically, including both electron and electron--photon correlation. The frequency dependence, not accessible by finite-difference schemes, exhibits poles at the polaritonic excitation energies.
All working equations are explicitly presented and both polarized and unpolarized cavities are treated. We apply the \textsc{QED--LRCC} approach to study the resonant and off-resonant effects of the bilinear coupling and the dipole self-energy on the ground-state response functions of small molecules. By studying the dynamic polarizability, we show that the polaritonic Rabi splitting of excited states appears in the poles of the ground-state response function. The effects of strong light--matter coupling on the magnitude and the anisotropy of the static polarizability are elucidated both in polarized and in unpolarized setups. By comparing with calculations including only the dipole self-energy, we show that the off-resonant decrease of the polarizability is caused by the dipole self-energy and partly compensated by the bilinear coupling. These changes translate into modifications of the Raman activities, showing that cavity coupling can alter the spectroscopic response even off resonance. Moreover, tuning the cavity frequency close to the laser frequency enhances the Raman activities through pre-resonance with the photon-like polariton.
\section{Theory}
\subsection{Quantum Electrodynamical Coupled Cluster Theory}
This work focuses on optical cavities, \textit{i.e.} cavities confining light with frequencies in the range of the optical spectrum, giving rise to discrete photonic modes that interact with the matter system. The method presented here neglects cavity losses and the effects of temperature and of the cavity walls, but can account for multiple field modes and different cavity polarizations, including the unpolarized case. This idealized coupling can be illustrated with the Jaynes--Cummings model,\cite{gerry2023introductory} which describes a two-level system interacting with a single quantized mode of an optical cavity within the rotating-wave approximation.
The model has three free parameters: the excitation frequency $\omega_a$ of the two-level system, the detuning $\delta = \omega_a - \omega_c$ from the cavity frequency $\omega_c$, and the strength of the light--matter coupling, given by the coupling constant $g_c$, which is proportional to the transition dipole moment $d$. Atomic units are used throughout unless stated otherwise.
The two eigenstates of the Jaynes--Cummings Hamiltonian in the single-excitation manifold are referred to as the lower and upper polaritons and can be written as linear combinations of the uncoupled states in which either the two-level system is excited $| e,0\rangle$ or the cavity mode contains one photon $| g,1\rangle$. The energy difference between the polaritonic states, called the Rabi frequency or Rabi splitting, depends on the coupling strength and the detuning as $ \Omega(\delta) = \sqrt{\delta^2+4g_c^2} $.

The Jaynes--Cummings model neglects the counter-rotating terms and the dipole self-energy, which are responsible for the off-resonant effects discussed below.
To describe the electronic structure of molecules coupled to the modes $\alpha$ of a Fabry--P\'erot cavity, we therefore start with the full Pauli--Fierz Hamiltonian written in the length gauge, consisting of the molecular $\mathcal{H}_\text{mol}$, the photonic field, the bilinear coupling, and the dipole self-energy parts,\cite{ruggenthaler2014quantum,rokaj2018,schafer2020} where the last two depend on the projection of the molecular dipole moment $\pmb{\mu}$ onto the polarization vector $\pmb{\varepsilon}_\alpha$ of the cavity mode~$\alpha$ with frequency $\omega_\alpha$ and photon creation and annihilation operators $b_\alpha^\dagger$ and $b_\alpha$:

\begin{equation}
\begin{split}
       \mathcal{H} = \mathcal{H}_\text{mol} &+ \sum_\alpha \omega_\alpha b_\alpha^\dagger b_\alpha - \sum_\alpha \sqrt{\frac{\omega_\alpha}{2}}\, \lambda\, (b_\alpha^\dagger + b_\alpha)(\pmb{\varepsilon}_\alpha \cdot \pmb{\mu}) \\
       &+ \frac12 \sum_\alpha \lambda^2 (\pmb{\varepsilon}_\alpha \cdot \pmb{\mu})^2.
\end{split}
       \label{Pauli-FierzI}
\end{equation}
Here, the parameter $\lambda$ is an effective coupling strength that scales with the inverse square root of the cavity volume.
For a single linearly polarized mode, each sum contains a term with $\omega_\alpha = \omega_c$, the cavity frequency, whereas an unpolarized cavity is described by two degenerate modes ($\omega_1 = \omega_2 = \omega_c$) with the same coupling strength $\lambda$ and orthogonal polarization vectors $\pmb{\varepsilon}_1$ and $\pmb{\varepsilon}_2$ perpendicular to the cavity axis.\cite{monzel2026polaritonic_unpol} The coupling strengths used in this work (mostly $\lambda \le 0.1$~a.u.; up to 0.5~a.u.\ for \ce{H2O} and Ne to show the trends) correspond to 
the effective mode volumes of a few cubic nanometers or less reached in plasmonic nano- and picocavities, where single-molecule strong coupling has been observed.\cite{chikkaraddy2016,benz2016} For $N$ molecules in a larger cavity, the Rabi splitting scales with $\sqrt{N}$, which is captured by an effective $\lambda \propto \sqrt{N}$, whereas it is debated whether the ground-state properties of the individual molecules are also modified in this collective regime.\cite{martinez2018,sidler2021} Restricting Eq.~\eqref{Pauli-FierzI} to a single mode and two electronic states, neglecting the dipole self-energy, and applying the rotating-wave approximation recovers the Jaynes--Cummings model with $g_c = \sqrt{\omega_c/2}\,\lambda\, d$, where $d = \langle e|\,\pmb{\varepsilon}\cdot\pmb{\mu}\,|g\rangle$ is the transition dipole moment projected onto the polarization vector of the mode.

In Eq.~\eqref{Pauli-FierzI} and in the following Sections, $b_\alpha^\dagger $ and $b_\alpha$ are the bosonic creation and annihilation operators of photon mode $\alpha$, with the photonic states expanded in the number state basis.
The fermionic creation and annihilation operators of molecular orbital $p$, which enter through the second-quantized forms of $\mathcal{H}_\text{mol}$ and $\pmb{\mu}$, are denoted by $a_p^\dagger$ and $a_p$.
Throughout, the indices $i, j, k, \ldots$ refer to occupied, $a, b, c, \ldots$ to virtual, $p, q, r, s$ to general orbitals, $\alpha$ and $\beta$ to photon modes, and $u$ and $v$ to Cartesian components.

To extend the Hartree--Fock approach to the Pauli--Fierz Hamiltonian (\textsc{QED--HF}), Eq.~\eqref{Pauli-FierzI} is transformed with a unitary coherent-state transformation on the photonic degrees of freedom,\cite{mctague2022non,haugland2020coupled} resulting in a Hamiltonian in which $\pmb{\mu}$ is replaced by $\pmb{\mu} - \langle\pmb{\mu}\rangle$ where $\langle\pmb{\mu}\rangle$ is the expectation value of the dipole operator with respect to the \textsc{QED--HF} Slater determinant. The \textsc{QED--HF} wave function is a product of this Slater determinant and the photonic vacuum, and the \textsc{QED--HF} equations are solved self-consistently for the electronic degrees of freedom, with $\langle\pmb{\mu}\rangle$ updated in each iteration.
This transformation yields an origin-invariant Hamiltonian in the length gauge, and the resulting \textsc{QED--HF} wave function provides a suitable reference for post-Hartree--Fock theories.

As in conventional electronic structure theory, post-Hartree--Fock methods can be formulated based on the \textsc{QED--HF} reference.\cite{bauman2025perspective,mandal2023theoretical}
For this work, the most relevant correlation method is the \textsc{QED} coupled-cluster (\textsc{QED--CC}) method,\cite{haugland2020coupled,mordovina2020,deprince2021,folkestad2020} which extends the cluster operator by photonic and mixed electron--photon excitations. For \textsc{QED--CCSD--1--SD}, which includes single and double electronic excitations, single photonic excitations, and the corresponding mixed excitations, it reads
\begin{equation}
   T = T_1 + T_2 + \Gamma_1 + S^1_1 + S^1_2  \; ,
    \label{QEDCC_cluster}
\end{equation}
where $T_n$ contains electronic, $\Gamma_m$ photonic, and $S^m_n $ mixed excitations:
\begin{equation}
    \begin{split}
     T_1 &= \sum_{ai}t_{ai}a_a^\dagger a_i; \quad \quad \quad \; T_2 = \frac{1}{4} \sum_{abij}t_{abij} a_a^\dagger  a_b^\dagger  a_j a_i  \\
     \Gamma_1 &= \sum_\alpha t^\alpha b_\alpha^\dagger  \\
     S_1^1 &= \sum_{ai\alpha} t^\alpha_{ai} b_\alpha^\dagger  a_a^\dagger  a_i; \quad \quad
     S_2^1 = \frac{1}{4} \sum_{abij\alpha}t^\alpha_{abij} b_\alpha^\dagger  a_a^\dagger  a_b^\dagger  a_j a_i .
        \end{split}
\label{TSG_ops}
\end{equation}
The resulting \textsc{QED--CC} amplitude and $\Lambda$ equations can be found in Refs.~\citenum{haugland2020coupled} and~\citenum{monzel2024diagrams}; Ref.~\citenum{monzel2024diagrams} also presents the diagrammatic derivation of the \textsc{QED} equation-of-motion coupled-cluster equations and one-electron reduced density matrices.

\subsection{Dipole--Dipole Polarizabilities in Coupled-Cluster Theory}
The dipole--dipole polarizability (hereafter referred to simply as the polarizability) describes the linear response of the dipole moment to a perturbing homogeneous electric field:
\begin{equation}
  \alpha_{uv}(\omega) = \left.\frac{\partial \mu_u(\omega)}{\partial F_v(\omega)}\right|_{\mathbf{F}=0} \; .
   \label{pol_def}
\end{equation}
The polarizability is a second-rank tensor, whose element $\alpha_{uv}(\omega)$ represents the response of the $u$-th component of the dipole moment to the $v$-th component of a perturbing field $\mathbf{F}$, oscillating with frequency $\omega$, not to be confused with the cavity frequency $\omega_c$.
For a molecule in a cavity, $\mathbf{F}$ is a classical external field not part of the quantized cavity modes, and the polarizability describes the response of the coupled molecule--photon system, including contributions mediated by the cavity photons. The frequency-dependent polarizability is called dynamic, and its limit for $\omega \rightarrow 0$ is called the static polarizability. 
Since individual tensor elements of Eq.~\eqref{pol_def} depend on the spatial orientation of the system, two rotational invariants 
of the polarizability tensor $\boldsymbol{\alpha}$ are commonly used instead:\cite{stonebook} the mean polarizability $\bar{\alpha}$ and the anisotropy $\Delta \alpha $, defined as
\begin{equation}
    \bar{\alpha}= \frac{1}{3}\mathrm{Tr}(\boldsymbol \alpha)
\end{equation}
and
\begin{equation}
\begin{split}
(\Delta \alpha )^2={}&3(\alpha_{xy}^2+\alpha_{xz}^2+\alpha_{yz}^2) \\
&+ \frac{1}{2} [(\alpha_{xx}-\alpha_{yy})^2+(\alpha_{xx}-\alpha_{zz})^2+(\alpha_{yy}-\alpha_{zz})^2] \; ,
\end{split}
\end{equation}
respectively. For a molecule in a cavity, $\bar{\alpha}$ and $\Delta\alpha$ are invariant only under a joint rotation of molecule and cavity, so that the orientation of the molecule relative to the cavity polarization remains a physical parameter.

The polarizability is a key quantity in describing molecular and material properties such as the dielectric constant and refractive index, Stark shifts, intermolecular interactions, chemical hardness and, through its derivatives with respect to nuclear displacements, Raman activities.\cite{Karplus1964,bonin1997electric,parr1983,ghanty1993,goger2024four,PRL_L4,goger2023data,Hohm2000,Xie2015} In principle, any electronic structure method, including its QED extensions, that allows an external electric field to be included in the Hamiltonian can be used to calculate the polarizability. Within a finite-field approach, the static polarizability is obtained as the negative second derivative of the total energy with respect to the components of the applied electric field, evaluated numerically by finite differences.
For molecules in cavities, this route has recently been followed at the QED full configuration interaction and \textsc{QED--CCSD} levels.\cite{zalialiutdinov2026fci}
If the dipole moment is available analytically, a mixed approach can be employed in which %the analytically calculated dipole moment 
it is differentiated numerically once with respect to the field components. Alternatively, analytic derivative techniques or linear response theory can be used.
These approaches avoid the numerical errors associated with the choice of the field strength, are computationally more efficient, and can also be extended to responses to frequency-dependent perturbations.

Within coupled-cluster theory, molecular properties such as the dipole moment, whose field derivative defines the polarizability, are calculated starting from the energy functional\cite{salter1989analytic,shavitt2009many} written in terms of the similarity-transformed Hamiltonian $\bar{\mathcal{H}} = (\mathcal{H}_N e^T)_c$ as
\begin{equation}
  \mathcal{L} = \braket{0|(1 +\Lambda)\bar{\mathcal{H}}|0} \; ,
   \label{energy_functional}
\end{equation}
where $\mathcal{H}_N$ is in normal-ordered form, $\ket{0}$ denotes the \textsc{HF} reference, and $T$ is the \textsc{CC} cluster operator.
For the QED extension presented in this work, $\mathcal{H}_N$ is the normal-ordered, coherent-state-transformed Pauli--Fierz Hamiltonian, $\ket{0}$ is the \textsc{QED--HF} reference (Slater determinant times photonic vacuum), and $T$ is the \textsc{QED--CC} cluster operator of Eq.~\eqref{QEDCC_cluster}.
Eq.~\eqref{energy_functional} introduces the linear de-excitation operator, which for \textsc{QED--CCSD--1--SD} reads
\begin{equation}
  \Lambda = \Lambda_1 + \Lambda_2 + \Lambda_{\Gamma_1} + \Lambda_{S^1_1} + \Lambda_{S^1_2} \; ,
  \label{Lambda_op}
\end{equation}
with the electronic, photonic, and mixed de-excitation operators
\begin{equation}
    \begin{split}
     \Lambda_1 &= \sum_{ai}\lambda_{ai}\left\{a_i^\dagger a_a\right\}; \quad \quad \quad \; \Lambda_2 = \frac{1}{4} \sum_{abij}\lambda_{abij} \left\{a_i^\dagger a_a a_j^\dagger a_b\right\}  \\
     \Lambda_{\Gamma_1} &= \sum_\alpha \lambda^\alpha b_\alpha  \\
     \Lambda_{S^1_1} &= \sum_{ai\alpha} \lambda^\alpha_{ai}\, b_\alpha \left\{a_i^\dagger a_a\right\}; \quad \quad
     \Lambda_{S^1_2} = \frac{1}{4} \sum_{abij\alpha}\lambda^\alpha_{abij}\, b_\alpha \left\{a_i^\dagger a_a a_j^\dagger a_b\right\} .
    \end{split}
\label{Lambda_ops}
\end{equation}

Making the functional stationary with respect to the $\lambda$ amplitudes yields the coupled-cluster amplitude (right-hand) equations
\begin{equation}
    0 = \braket{I|\bar{\mathcal{H}}|0} ,
    \label{CC_eqns}
\end{equation}
and making it stationary with respect to the $t$ amplitudes yields the $\Lambda$ (left-hand) equations
\begin{equation}
    0 = \braket{0|(1+\Lambda) [\bar{\mathcal{H}},\tau_I]|0}  \; ,
    \label{lambda_eqns}
\end{equation}
where $\tau_I$ is the excitation operator associated with the excitation $I$ and $\bra{I} = \bra{0}\tau_I^\dagger$. In \textsc{QED--CC}, $I$ runs over electronic, photonic, and mixed excitations.

The one-electron reduced density matrix is expressed in terms of the $t$ and $\lambda$ amplitudes obtained from these equations, \textit{i.e.},
\begin{equation}
    %D_{pq} = \braket{0|(1+\Lambda)\, e^{-T}\{a_p^\dagger a_q\}e^{T}|0} \; ,
    D_{pq} = \braket{0|(1+\Lambda)\, e^{-T}\{a_q^\dagger a_p\}e^{T}|0} \; ,
    \label{densmat}
\end{equation}
and in \textsc{QED--CC} additionally contains contributions from the photonic and mixed amplitudes.\cite{monzel2024diagrams} 
The $u$-th component of the electronic dipole moment is obtained by contracting $D_{pq}$ with the dipole integrals $\mu_{u,pq}$:
\begin{equation}
    \mu_u = \sum_{pq} \mu_{u,pq} D_{pq} \; .
    \label{dipmom_densmat}
\end{equation}
The $uv$ component of the static polarizability is obtained as the derivative of Eq.~\eqref{dipmom_densmat} with respect to the $v$-th component $F_v$ of an external homogeneous electric field entering the Hamiltonian as $\mathcal{H}(\mathbf{F}) = \mathcal{H} - \mathbf{F}\cdot\pmb{\mu}$, that is, as the negative second derivative of the energy functional:

\begin{equation}
   \alpha_{uv} = 
   -\frac{d^2 \mathcal{L}}{d F_u\, d F_v} = 
   \frac{d \mu_u}{d F_v} = \sum_{pq} \mu_{u,pq} \frac{d D_{pq}}{d F_v} \; .
    \label{alpha_densmat}
\end{equation}

Since $D_{pq}$ depends on
the $\lambda$ and $t$ amplitudes, its %while its derivative %of the density matrix 
%requires their derivatives. 
field derivative requires the perturbed amplitudes $dt/dF_v$ and $d\lambda/dF_v$ for all electronic, photonic, and mixed excitations.
The equations for the electronic density matrix are given in Refs.~\citenum{shavitt2009many} and~\citenum{GaussStanton_NMR}, and the photonic and mixed contributions in diagrammatic form in Ref.~\citenum{monzel2024diagrams}; they are therefore not reproduced here.
The equations for the derivative of the density matrix with respect to magnetic perturbations are found in Ref.~\citenum{GaussStanton_NMR} and apply analogously to electric fields. 
For an electric perturbation, the basis functions do not depend on the field. Therefore, all terms containing derivatives of the two-electron integrals in the atomic orbital basis vanish, and the explicit derivative of the Fock matrix is given by the negative dipole integrals, resulting in significant simplifications. 
The same holds for the bilinear and dipole self-energy terms in \textsc{QED--CC}, which are built from field-independent dipole and quadrupole integrals.
For an external electric field, the equations for the perturbed $t$ and $\lambda$ amplitudes are obtained by differentiating the defining Eqs.~\eqref{CC_eqns} and \eqref{lambda_eqns}:\cite{nanda2016static}
\begin{equation}
    0 = -\braket{I|e^{-T}\mu_u e^T|0} + \braket{I|[\bar{\mathcal{H}},T^{(u)}]|0}\; ,
    \label{ampder_eqns}
\end{equation}
\begin{equation}
\begin{split}
   0 ={}& \braket{0|\Lambda^{(u)} [\bar{\mathcal{H}},\tau_I]|0} - \braket{0|(1+\Lambda)[e^{-T}\mu_u e^T,\tau_I]|0} \\
   &+ \braket{0|(1+\Lambda)[[\bar{\mathcal{H}},T^{(u)}], \tau_I]|0} \; ,
\end{split}
    \label{lambdader_eqns}
\end{equation}
where $T^{(u)} = dT/dF_u$ and $\Lambda^{(u)} = d\Lambda/dF_u$ contain the perturbed amplitudes.

\begin{equation}
  T^{(u)} = \sum_I \frac{dt_I}{dF_u}\,\tau_I \; , \qquad
  \Lambda^{(u)} = \sum_I \frac{d\lambda_I}{dF_u}\,\tau_I^\dagger \; ,
\label{operators}
\end{equation}
where, as in Eq.~\eqref{lambda_eqns}, $I$ runs over all electronic, photonic, and mixed excitations of Eqs.~\eqref{TSG_ops} and~\eqref{Lambda_ops}.

To obtain polarizabilities at real frequencies, Eqs.~\eqref{ampder_eqns} and~\eqref{lambdader_eqns} are modified by an additional frequency-dependent term, resulting in equations that are equivalent to the linear-response coupled-cluster formalism.\cite{KallayGauss_LRCC,kobayashi1994calculation} 
Within linear-response coupled-cluster theory, orbital relaxation contributions are not included in the density matrix $D_{pq}$ to avoid additional non-physical poles 
at the time-dependent Hartree--Fock excitation energies.
In \textsc{QED--LRCC}, this also implies that $\langle\pmb{\mu}\rangle$ in the coherent-state transformation is kept at its field-free \textsc{QED--HF} value.\cite{LiebenthalRelaxed}
The \textsc{LRCC} equations then read:
\begin{equation}
   0 = - \braket{I|e^{-T}\mu_u e^T|0} +\braket{I|[\bar{\mathcal{H}},T^{(u)}(\omega)] - \omega T^{(u)}(\omega)|0} \; ,
    \label{LRCC_T}
\end{equation}
and
\begin{equation}
\begin{split}
  0 ={}& \braket{0|\Lambda^{(u)}(\omega)\big([\bar{\mathcal{H}},\tau_I] + \omega \tau_I\big)|0} - \braket{0|(1+\Lambda)[e^{-T}\mu_u e^T,\tau_I]|0} \\
  &+ \braket{0|(1+\Lambda)[[\bar{\mathcal{H}},T^{(u)}(\omega)], \tau_I]|0} \; .
\end{split}
    \label{LRCC_L}
\end{equation}

\subsection{QED Linear-Response Coupled-Cluster Theory}
In the \textsc{LRCC} equations, Eqs.~\eqref{LRCC_T} and~\eqref{LRCC_L}, additional \textsc{QED}-specific terms arise from contractions over photonic indices and from the inclusion of photonic and mixed electron--photon excitations in the projection space.
Eq.~\eqref{alpha_densmat} retains its form in \textsc{QED--CC}, since the molecular dipole operator acts only on the electronic degrees of freedom.
However, the density matrix $D_{pq}$ and its derivative now contain contributions from the photonic and mixed amplitudes.\cite{castagnola2024polaritonic}
This section shows the additional terms required for the \textsc{QED--LRCCSD--1--SD} contraction scheme.

\begin{figure}[h!]
    \centering
    % the one-line diagram (11.1 cm) is split into two rows at its natural size to fit one column
    \includegraphics[trim=0 0 167bp 0, clip]{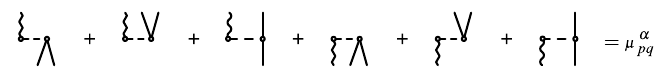}\\[4pt]
    \hspace*{1.2cm}\includegraphics[trim=149bp 0 0 0, clip]{figures/qed_dipole.pdf}
    \caption{Diagrammatic representation of the bilinear electron--photon coupling elements
    $\mu^\alpha_{pq} = -\sqrt{\omega_\alpha/2}\,\lambda\,\pmb{\varepsilon}_\alpha\cdot(\pmb{\mu}-\langle\pmb{\mu}\rangle)_{pq}$. Wavy lines denote photons of mode $\alpha$ (upper row: creation, lower row: annihilation), the dashed line the electron--photon interaction, and solid lines electronic particle and hole lines.
    }
    %of the mixed electronic-photonic dipole integrals.}
    \label{bilinear}
\end{figure}

The inhomogeneous terms of the right-hand ($T^{(u)}$) and left-hand ($\Lambda^{(u)}$) response equations are given in Tables~\ref{Table:eqns_right} and \ref{Table:eqns_left}, respectively. 
Since the right-hand inhomogeneity contains only the dipole operator and the ground-state $t$ amplitudes, its contributions to purely electronic excitations have the same form as in the non-QED case (\textit{cf.} ESI in Ref.~\citenum{nanda2016static}), and \textsc{QED}-specific terms only appear for photonic and mixed excitations. This is no longer the case for the left-hand equations, since their inhomogeneity contains the similarity-transformed Hamiltonian $\bar{\mathcal{H}}$ as well as the operators $\Lambda$ and $T^{(u)}$, all of which include photonic and mixed contributions.
While the dipole self-energy only modifies the one- and two-electron integrals, the bilinear coupling gives rise to new \textsc{QED}-specific terms, whose diagrammatic elements are shown in Fig.~\ref{bilinear}.

The notation used in the Tables for the inhomogeneous terms and the intermediates is as follows:
\begin{itemize}
     \item The notation for the amplitudes of $T$ and $\Lambda$ follows standard coupled-cluster conventions. Excitation and de-excitation amplitudes are denoted by $t$ and $\lambda$, respectively, with the virtual indices first as in Eqs.~\eqref{TSG_ops} and~\eqref{Lambda_ops}. Photonic and mixed electron--photon amplitudes carry the photon mode as a superscript, $t^\beta$, $t^\beta_{ai}$, and $t^\beta_{abij}$. The corresponding de-excitation amplitudes are denoted analogously as $\lambda^\beta$, $\lambda^\beta_{ai}$, and $\lambda^\beta_{abij}$ (not to be confused with the coupling strength $\lambda$).
     
     \item $f_{pq}$ and $\langle pq||rs\rangle = \langle pq|rs\rangle - \langle pq|sr\rangle$ denote the Fock matrix and the antisymmetrized two-electron integrals of the \textsc{QED--HF} reference, which contain the dipole self-energy contributions. $\mu^\alpha_{pq}$ denotes the matrix elements of the bilinear coupling operator $-\sqrt{\omega_\alpha/2}\,\lambda\,\pmb{\varepsilon}_\alpha\cdot(\pmb{\mu}-\langle\pmb{\mu}\rangle)$ of mode $\alpha$ in the coherent-state basis (Fig.~\ref{bilinear}), whereas $\mu_{pq}$ without a photon index denotes the dipole integrals (\textit{i.e.}, $\mu_{u,pq}$ for the perturbing field component $F_u$).
     
    \item Repeated indices imply summation. In the tables, the virtual indices run over $a$--$g$ and the occupied indices over $i$--$o$. For photonic indices, it is clear from the context whether the corresponding operator creates or annihilates a photon. Antisymmetrization with respect to two indices is denoted by permutation operators such as $P(ab)$, with $P(ab)f(a,b) = f(a,b) - f(b,a)$.
    
    \item $\bra{^a_i}$ and $\bra{^{ab}_{ij}}$ denote bra states with a single and a double electronic excitation and no photons, $\bra{\alpha}$ a bra state with one photon in mode $\alpha$ and no electronic excitation, and $\bra{\alpha^a_i}$ and $\bra{\alpha^{ab}_{ij}}$ the corresponding mixed states with one photon in mode $\alpha$.
    
    \item In the tables, a bar over an amplitude denotes its derivative with respect to the field component $F_u$, \textit{e.g.}, $\bar{\lambda}_{ai} = d\lambda_{ai}/dF_u$. For the intermediates of Table~\ref{Table:eqns_right}, the bar denotes the explicit field derivative at fixed amplitudes. A tilde denotes the field derivative of an intermediate at fixed $\Lambda$, \textit{i.e.}, including its dependence on the amplitudes through $\bar{t}$; the tilded intermediates are defined in the ESI$^\dag$.

    \item In the tables, $\mu$ denotes the component $\mu_u$ of the dipole operator along the field direction $u$; the equations have the same form for $u = x, y, z$.
    Cartesian indices are likewise omitted for the derivatives $\bar{t}$ and $\bar{\lambda}$ as well as for the density-matrix derivatives.

\end{itemize}
%Because the left-hand-side inhomogeneities are considerably more complex than those on the right-hand side, the corresponding intermediates are provided in the ESI.
Because the inhomogeneities of the left-hand equations are considerably more complex than those of the right-hand equations, the corresponding intermediates are provided in the ESI$^\dag$.

\begin{table}[!ht]
\small
\caption{Inhomogeneous terms $-\langle I|e^{-T}\mu_u e^{T}|0\rangle$ of the right-hand response equations [Eq.~\eqref{LRCC_T}] in the \textsc{QED--LRCC} method, with intermediates defined below.}
\label{Table:eqns_right}
\renewcommand{\arraystretch}{1.4}
\begin{tabular*}{\columnwidth}{@{}>{$}l<{$}@{\;}>{$}c<{$}@{\;}>{$}l<{$}@{\extracolsep{\fill}}l@{}}
\toprule
-\langle{}^{a}_{i}|e^{-T}\mu e^{T}|0\rangle & = & -\mu_{ai} + \bar{\mathcal{F}}_{ae} t_{ei} - \bar{\mathcal{F}}_{mi} t_{am} - \mu_{me} t_{aeim} \\
-\langle{}^{ab}_{ij}|e^{-T}\mu e^{T}|0\rangle & = & P(ab) \bar{\mathcal{F}}_{ae} t_{ebij} - P(ij) \bar{\mathcal{F}}_{mj} t_{abim} \\
 & - & P(ab) \bar{\mathcal{X}}_{ae} t_{ebij} - P(ij) \bar{\mathcal{X}}_{jm} t_{abim} \\
-\langle\alpha|e^{-T}\mu e^{T}|0\rangle & = & -\mu_{me} t^{\alpha}_{em} \\
-\langle\alpha{}^{a}_{i}|e^{-T}\mu e^{T}|0\rangle & = & \bar{\mathcal{F}}_{ae} t^{\alpha}_{ei} - \bar{\mathcal{F}}_{mi} t^{\alpha}_{am} - \mu_{me} t^{\alpha}_{aeim} \\
 & - & \bar{\mathcal{X}}_{ae} t^{\alpha}_{ei} - \bar{\mathcal{X}}_{im} t^{\alpha}_{am} \\
-\langle\alpha{}^{ab}_{ij}|e^{-T}\mu e^{T}|0\rangle & = & P(ab) \bar{\mathcal{F}}_{ae} t^{\alpha}_{ebij} - P(ij) \bar{\mathcal{F}}_{mj} t^{\alpha}_{abim} \\
 & - & P(ab) \bar{\mathcal{X}}_{ae} t^{\alpha}_{ebij} - P(ij) \bar{\mathcal{X}}_{jm} t^{\alpha}_{abim} \\
 & + & P(ab) \bar{\mathcal{F}}^{\alpha}_{ae} t_{ebij} - P(ij) \bar{\mathcal{F}}^{\alpha}_{mj} t_{abim} \\
\midrule
\end{tabular*}
\begin{tabular*}{\columnwidth}{@{}>{$}l<{$}@{\;}>{$}c<{$}@{\;}>{$}l<{$}@{\extracolsep{\fill}}>{$}l<{$}@{\extracolsep{0pt}\;}>{$}c<{$}@{\;}>{$}l<{$}@{}}
\bar{\mathcal{F}}_{ab} & = & -\mu_{ab} + \tfrac{1}{2} t_{am} \mu_{mb} & \bar{\mathcal{F}}_{ij} & = & -\mu_{ij} - \tfrac{1}{2} t_{ej} \mu_{ie} \\
\bar{\mathcal{X}}_{ab} & = & -\tfrac{1}{2} t_{am} \mu_{mb} & \bar{\mathcal{X}}_{ij} & = & -\tfrac{1}{2} t_{ei} \mu_{je} \\
\bar{\mathcal{F}}^{\alpha}_{ab} & = & t^{\alpha}_{am} \mu_{mb} & \bar{\mathcal{F}}^{\alpha}_{ij} & = & -t^{\alpha}_{ej} \mu_{ie} \\
\bottomrule
\end{tabular*}
\end{table}

\begin{table*}[!ht]
\small
\caption{Inhomogeneous terms of the left-hand response equations [Eq.~\eqref{LRCC_L}] in the \textsc{QED--LRCC} method. Terms containing $\Lambda^{(u)}$ belong to the homogeneous part of Eq.~\eqref{LRCC_L} and are not listed. The intermediates are defined in Tables~S1 and S2 of the ESI$^\dag$.}
\label{Table:eqns_left}
\renewcommand{\arraystretch}{1.3}
\begin{tabular*}{\textwidth}{@{}>{$}l<{$}@{\;}>{$}c<{$}@{\;}>{$}l<{$}@{\extracolsep{\fill}}l@{}}
\toprule
\langle0|(1+\Lambda) [-e^{-T}\mu_u e^T + [\bar{\mathcal{H}},T^{(u)}],\tau^a_i] |0\rangle
 & = & \tilde{\mathcal{F}}_{ia} + \tilde{\mathcal{F}}_{ea} \lambda_{ei} - \tilde{\mathcal{F}}_{im} \lambda_{am} + \tilde{\mathcal{W}}_{ieam} \lambda_{em} - \tfrac{1}{2} \tilde{\mathcal{W}}_{efam} \lambda_{efmi} - \tfrac{1}{2} \tilde{\mathcal{W}}_{iemn} \lambda_{aemn} \\
 & + & \tilde{\mathcal{F}}^{\beta}_{ia} \lambda^{\beta} + \tilde{\mathcal{F}}^{\beta}_{ea} \lambda^{\beta}_{ei} - \tilde{\mathcal{F}}^{\beta}_{im} \lambda^{\beta}_{am} - \tfrac{1}{2} \tilde{\mathcal{W}}^{\beta}_{efam} \lambda^{\beta}_{efmi} - \tfrac{1}{2} \tilde{\mathcal{W}}^{\beta}_{iemn} \lambda^{\beta}_{aemn} \\
 & + & \tilde{\mathcal{G}}_{em} \langle mi||ea\rangle + \tilde{\mathcal{G}}^{\beta} \mu^{\beta}_{ia} - \tilde{\mathcal{W}}_{oina} \mathcal{G}_{no} - \mathcal{W}_{oina} \tilde{\mathcal{G}}_{no} + \tilde{\mathcal{W}}_{gifa} \mathcal{G}_{fg} + \mathcal{W}_{gifa} \tilde{\mathcal{G}}_{fg} \\
\midrule
\langle0|(1+\Lambda) [-e^{-T}\mu_u e^T + [\bar{\mathcal{H}},T^{(u)}],\tau^{ab}_{ij}] |0\rangle
 & = & P(ab) \tilde{\mathcal{F}}_{ea} \lambda_{ebij} - P(ij) \tilde{\mathcal{F}}_{jm} \lambda_{abim} + P(ab)P(ij) \tilde{\mathcal{F}}_{ia} \lambda_{bj} + P(ab)P(ij) \tilde{\mathcal{W}}_{jebm} \lambda_{aeim} - P(ab) \tilde{\mathcal{W}}_{ijmb} \lambda_{am} \\
 & + & P(ij) \tilde{\mathcal{W}}_{ejab} \lambda_{ei} + \tfrac{1}{2} \tilde{\mathcal{W}}_{ijmn} \lambda_{abmn} + \tfrac{1}{2} \tilde{\mathcal{W}}_{efab} \lambda_{efij} + P(ab)P(ij) \tilde{\mathcal{F}}^{\beta}_{jb} \lambda^{\beta}_{ai} + P(ab) \tilde{\mathcal{F}}^{\beta}_{ea} \lambda^{\beta}_{ebij} - P(ij) \tilde{\mathcal{F}}^{\beta}_{im} \lambda^{\beta}_{abmj} \\
 & + & P(ab)P(ij) \tilde{\mathcal{W}}^{\beta}_{jebm} \lambda^{\beta}_{aeim} + \tfrac{1}{2} \tilde{\mathcal{W}}^{\beta}_{ijmn} \lambda^{\beta}_{abmn} + \tfrac{1}{2} \tilde{\mathcal{W}}^{\beta}_{efab} \lambda^{\beta}_{efij} - P(ab) \tilde{\mathcal{G}}_{fb} \langle ij||af\rangle - P(ij) \tilde{\mathcal{G}}_{in} \langle nj||ab\rangle \\
\midrule
\langle0|(1+\Lambda) [-e^{-T}\mu_u e^T + [\bar{\mathcal{H}},T^{(u)}],\tau^{\alpha}] |0\rangle
 & = & \tilde{\mathcal{D}}^{\alpha} + \tilde{\mathcal{D}}^{\alpha}_{em} \lambda_{em} + \tilde{\mathcal{D}}^{\alpha\beta} \lambda^{\beta} + \tilde{\mathcal{G}}_{em} \mu^{\alpha}_{me} + \tilde{\mathcal{D}}^{\alpha}_{gf} \mathcal{G}_{fg} + \mathcal{D}^{\alpha}_{gf} \tilde{\mathcal{G}}_{fg} - \tilde{\mathcal{D}}^{\alpha}_{on} \mathcal{G}_{no} - \mathcal{D}^{\alpha}_{on} \tilde{\mathcal{G}}_{no} \\
\midrule
\langle0|(1+\Lambda) [-e^{-T}\mu_u e^T + [\bar{\mathcal{H}},T^{(u)}],\tau^{\alpha a}_i] |0\rangle
 & = & \tilde{\mathcal{F}}_{ia} \lambda^{\alpha} + \tilde{\mathcal{F}}_{ea} \lambda^{\alpha}_{ei} - \tilde{\mathcal{F}}_{im} \lambda^{\alpha}_{am} + \tilde{\mathcal{W}}_{ieam} \lambda^{\alpha}_{em} - \tfrac{1}{2} \tilde{\mathcal{W}}_{efam} \lambda^{\alpha}_{efmi} - \tfrac{1}{2} \tilde{\mathcal{W}}_{iemn} \lambda^{\alpha}_{aemn} \\
 & + & \tilde{\mathcal{D}}^{\alpha} \lambda_{ai} + \tilde{\mathcal{D}}^{\alpha}_{ea} \lambda_{ei} - \tilde{\mathcal{D}}^{\alpha}_{im} \lambda_{am} + \tilde{\mathcal{D}}^{\alpha}_{em} \lambda_{aeim} + \tilde{\mathcal{D}}^{\alpha\beta} \lambda^{\beta}_{ai} + \tilde{\mathcal{D}}^{\alpha\beta}_{em} \lambda^{\beta}_{eami} \\
 & - & \mu^{\alpha}_{if} \tilde{\mathcal{G}}_{fa} - \mu^{\alpha}_{na} \tilde{\mathcal{G}}_{in} + \mu^{\beta}_{ia} \tilde{\mathcal{G}}^{\beta\alpha} - \tilde{\mathcal{W}}_{oina} \mathcal{G}^{\alpha}_{no} - \mathcal{W}_{oina} \tilde{\mathcal{G}}^{\alpha}_{no} + \tilde{\mathcal{W}}_{gifa} \mathcal{G}^{\alpha}_{fg} + \mathcal{W}_{gifa} \tilde{\mathcal{G}}^{\alpha}_{fg} \\
\midrule
\langle0|(1+\Lambda) [-e^{-T}\mu_u e^T + [\bar{\mathcal{H}},T^{(u)}],\tau^{\alpha ab}_{ij}] |0\rangle
 & = & P(ab) \tilde{\mathcal{F}}_{ea} \lambda^{\alpha}_{ebij} - P(ij) \tilde{\mathcal{F}}_{jm} \lambda^{\alpha}_{abim} + P(ab)P(ij) \tilde{\mathcal{F}}_{ia} \lambda^{\alpha}_{bj} + P(ab)P(ij) \tilde{\mathcal{W}}_{jebm} \lambda^{\alpha}_{aeim} - P(ab) \tilde{\mathcal{W}}_{ijmb} \lambda^{\alpha}_{am} \\
 & + & P(ij) \tilde{\mathcal{W}}_{ejab} \lambda^{\alpha}_{ei} + \tfrac{1}{2} \tilde{\mathcal{W}}_{ijmn} \lambda^{\alpha}_{abmn} + \tfrac{1}{2} \tilde{\mathcal{W}}_{efab} \lambda^{\alpha}_{efij} + \tilde{\mathcal{D}}^{\alpha} \lambda_{abij} + P(ab) \tilde{\mathcal{D}}^{\alpha}_{eb} \lambda_{aeij} - P(ij) \tilde{\mathcal{D}}^{\alpha}_{jm} \lambda_{abim} \\
 & + & \tilde{\mathcal{D}}^{\alpha\beta} \lambda^{\beta}_{abij} + P(ab) \tilde{\mathcal{D}}^{\alpha\beta}_{ea} \lambda^{\beta}_{ebij} - P(ij) \tilde{\mathcal{D}}^{\alpha\beta}_{jm} \lambda^{\beta}_{abim} - P(ab) \tilde{\mathcal{G}}^{\alpha}_{fb} \langle ij||af\rangle - P(ij) \tilde{\mathcal{G}}^{\alpha}_{in} \langle nj||ab\rangle \\
\bottomrule
\end{tabular*}
\end{table*}

After calculating the perturbed amplitudes $T^{(u)}$ and $\Lambda^{(u)}$, the derivative of the one-electron reduced density matrix is built and contracted with the dipole integrals according to Eq.~\eqref{alpha_densmat}. The \textsc{QED} contributions to the different blocks of the derivative of the density matrix are given in Eqs.~\eqref{d_ab}--\eqref{d_ai}, where $\leftarrow$ denotes terms added to the electronic expressions. 
Note that there are no \textsc{QED} contributions to the occupied-virtual block, which is given by $\bar{\lambda}_{ai}$ alone.

\begin{equation}
    \frac{d D_{ab}}{d F} \leftarrow - \tfrac{1}{2} t^\beta_{aemn} \bar{\lambda}^\beta_{ebmn} - \tfrac{1}{2} \bar{t}^\beta_{aemn} \lambda^\beta_{ebmn} + \bar{t}^\beta_{an} \lambda^\beta_{bn} + t^\beta_{an} \bar{\lambda}^\beta_{bn} \; ;
    \label{d_ab}
\end{equation}
\begin{equation}
    \frac{d D_{ij}}{d F} \leftarrow - \tfrac{1}{2} \bar{\lambda}^\beta_{efmi} t^\beta_{efmj} - \tfrac{1}{2} \lambda^\beta_{efmi} \bar{t}^\beta_{efmj} - \bar{\lambda}^\beta_{fi} t^\beta_{fj} - \lambda^\beta_{fi} \bar{t}^\beta_{fj} \; ;
    \label{d_ij}
\end{equation}
\begin{equation}
\begin{split}
    \frac{d D_{ai}}{d F} \leftarrow\; & \bar{\lambda}^\beta t^\beta_{ai} + \lambda^\beta \bar{t}^\beta_{ai} + \bar{\lambda}^\beta_{em} \big( t^\beta_{eami} - t^\beta_{ei} t_{am} - t_{ei} t^\beta_{am} \big) \\
    & + \lambda^\beta_{em} \big( \bar{t}^\beta_{eami} - \bar{t}^\beta_{ei} t_{am} - t^\beta_{ei} \bar{t}_{am} - \bar{t}_{ei} t^\beta_{am} - t_{ei} \bar{t}^\beta_{am} \big) \\
    & - \tfrac{1}{2} \bar{\lambda}^\beta_{efmn} \big( t_{afmn} t^\beta_{ei} + t^\beta_{afmn} t_{ei} \big) \\
    & - \tfrac{1}{2} \lambda^\beta_{efmn} \big( \bar{t}_{afmn} t^\beta_{ei} + t_{afmn} \bar{t}^\beta_{ei} + \bar{t}^\beta_{afmn} t_{ei} + t^\beta_{afmn} \bar{t}_{ei} \big) \\
    & - \tfrac{1}{2} \bar{\lambda}^\beta_{efmn} \big( t_{efmi} t^\beta_{an} + t^\beta_{efmi} t_{an} \big) \\
    & - \tfrac{1}{2} \lambda^\beta_{efmn} \big( \bar{t}_{efmi} t^\beta_{an} + t_{efmi} \bar{t}^\beta_{an} + \bar{t}^\beta_{efmi} t_{an} + t^\beta_{efmi} \bar{t}_{an} \big) \; ;
\end{split}
    \label{d_ai}
\end{equation}
\begin{equation}
    \frac{d D_{ia}}{d F} \leftarrow 0\; .
    \label{d_ia}
\end{equation}
% In Eq.~\eqref{d_ai}, the terms in which an electronic singles amplitude $t_{am}$ or $t_{ei}$ (or its derivative) multiplies a product of mixed amplitudes $\lambda^\beta t^\beta$ arise from the terms $t_{am} D_{mi} - D_{ae} t_{ei}$ of the conventional expression for $D_{ai}$ when the \textsc{QED} contributions to $D_{ij}$ and $D_{ab}$, evaluated with the \textsc{QED} contributions to $D_{ij}$ and $D_{ab}$ (cf. Eqs.~\eqref{d_ij} and~\eqref{d_ab}).

\begin{figure}[!ht]
  \centering
  \includegraphics{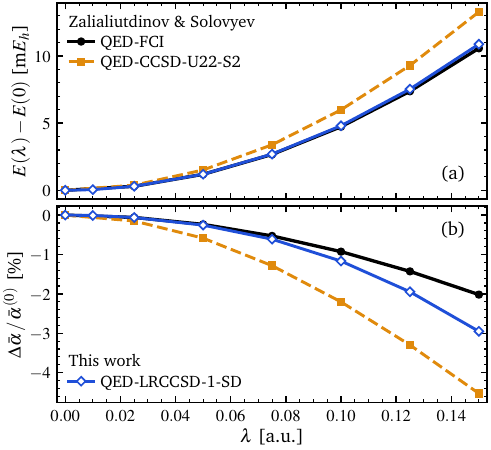}
  \caption{\ce{H2} at $R_e = 0.7414$~\AA{} (Sadlej basis) in a cavity polarized along the bond with $\omega_c = 0.4687\,E_h$: (a) cavity-induced change of the ground-state energy and (b) relative change of the mean static polarizability as a function of the coupling strength $\lambda$. \textsc{QED--CCSD--1--SD} energies and \textsc{QED--LRCCSD--1--SD} polarizabilities of this work are compared with the \textsc{QED--FCI} and \textsc{QED--CCSD--U22--S2} results of Zalialiutdinov and Solovyev.\cite{zalialiutdinov2026fci}}
    \label{benchmark}
\end{figure}

The \textsc{QED--HF} method\cite{haugland2020coupled} was implemented by some of us\cite{monzel2024diagrams,monzel2026polaritonic_unpol} in a development version of the \textsc{CFOUR} code.\cite{cfour,matthews2020coupled} To calculate the perturbed amplitudes in $T^{(u)}$ and $\Lambda^{(u)}$, the same routines can be used as for the \textsc{EOM--CC} $R$ and $L$ eigenvalue problems, with additional inhomogeneous terms that depend  on the dipole operator and, for $\Lambda^{(u)}$, on the perturbed $t$ amplitudes.\cite{nanda2016static}
Therefore, the \textsc{QED--LRCC} implementation builds on our previously published \textsc{QED--EOM--CC}\cite{haugland2020coupled} implementation\cite{monzel2024diagrams,monzel2026polaritonic_unpol} within the \textsc{QCumbre} code.\cite{qcumbre,hampe2017equation} In addition to verifying the analytic response against numerical derivatives within our implementation, we compare our results with the recent finite-field results of Zalialiutdinov and Solovyev,\cite{zalialiutdinov2026fci} who calculated polarizabilities numerically, using \textsc{FCI} for the electronic part and up to eight photons.

Fig.~\ref{benchmark} compares our \textsc{QED--CC} energies and \textsc{QED--LRCC} polarizabilities with the finite-field results of Ref.~\citenum{zalialiutdinov2026fci}.
Panel (a) shows the cavity-induced change of the ground-state energy of \ce{H2} and panel (b) the relative change of its mean static polarizability, both as a function of the coupling strength $\lambda$.
The reference results include both \textsc{QED--FCI} and \textsc{QED--CCSD--U22--S2} values, the latter including up to two photons.
Since \textsc{CCSD} is exact for the electronic part of a two-electron system, our \textsc{QED--CCSD--1--SD} energies agree closely with the \textsc{QED--FCI} energies.
The \textsc{QED--CCSD--U22--S2} values of Ref.~\citenum{zalialiutdinov2026fci} deviate more strongly from \textsc{QED--FCI}, by a nearly constant factor of about 1.25 for the energy shift, although they include up to two photons; the origin of this discrepancy is unclear to us.
The small remaining differences between our energies and \textsc{QED--FCI} stem from the truncation of the photonic and mixed excitations.
The relative decrease of the mean polarizability of \ce{H2} at $\lambda = 0.1$~a.u. is qualitatively consistent with the \textsc{QED--FCI} result (1.168\% vs.\ 0.928\%) and considerably closer to it than the \textsc{QED--CCSD--U22--S2} value of about 2.2\%. The deviation from \textsc{QED--FCI} increases with the coupling strength (2.9\% vs.\ 2.0\% at $\lambda = 0.15$~a.u.).
The \textsc{LRCC} approach presented here does not account for orbital relaxation.
For a purely electronic two-electron system, this would have no effect, since \textsc{CCSD} is then equivalent to \textsc{FCI} and therefore invariant to orbital rotations.
In the cavity, however, the coherent-state displacement $\langle\pmb{\mu}\rangle$ provides an additional degree of freedom, which in \textsc{QED--LRCC} is kept at its field-free \textsc{QED--HF} value. Neglecting its relaxation, together with the truncation of the photonic space to a single photon, may contribute to the remaining deviation from \textsc{QED--FCI}.
Nevertheless, it can be concluded that the analytical results of the \textsc{QED--LRCC} approach presented in this work qualitatively agree with the \textsc{QED--FCI} results obtained by numerical differentiation in Ref.~\citenum{zalialiutdinov2026fci}.

\section{Cavity Effects on Molecular Polarizabilities}
Having presented and validated the equations for the \textsc{QED--LRCC} method, we  now study the effect of strong coupling on the molecular polarizability. First, we use carbon monoxide to illustrate the effect of electronic strong coupling on the dynamic polarizability: when the cavity is resonant with an electronic excitation, the corresponding pole of the frequency-dependent polarizability splits into two polaritonic poles. 
Then, we study the change in the magnitude and in the anisotropy of the static polarizability of water. 
We show that the changes in the static polarizability are not due to the formation of excited-state polaritons, but arise from the dipole self-energy, which lowers the polarizability, and electron--photon correlation, which partly offsets this decrease. 
Throughout this section, we isolate the effect of the dipole self-energy by setting the bilinear coupling to zero and compare the results with those of the full calculations. Since the bilinear term does not contribute at the \textsc{QED--HF} level, the difference between the two reflects electron--photon correlation.
Using the neon atom, we further examine the connection between the cavity effects and the spatial extent of the electron density.
Finally, we show how the cavity-induced changes in the magnitude and anisotropy of the polarizability affect Raman activities of several diatomic molecules. These activities are strongly enhanced when the cavity frequency is tuned close to the laser frequency.

\subsection{Dynamic Polarizability and Excited-State Polaritons}

\begin{figure*}[!ht]
  \centering
  \includegraphics{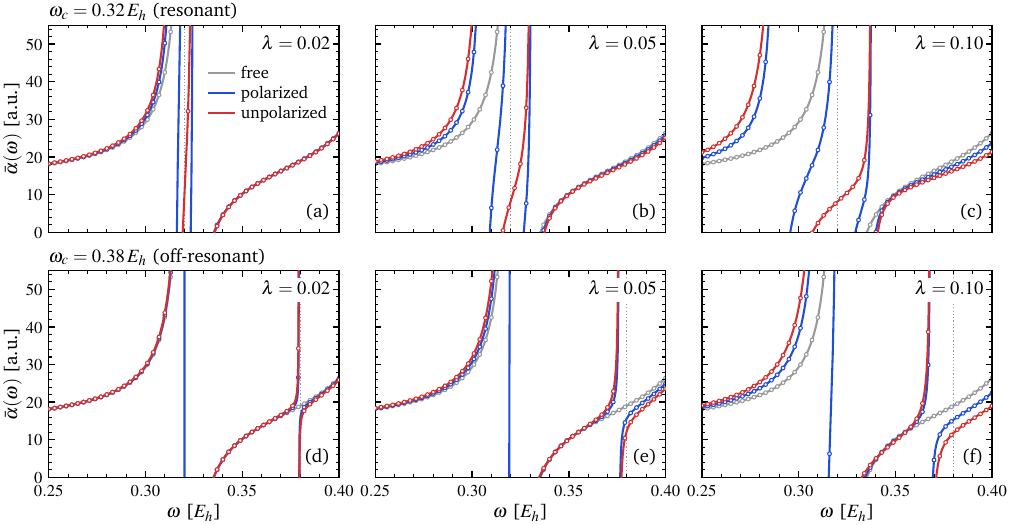}
  \caption{Mean dynamic polarizability $\bar{\alpha}$ of  \ce{CO} in the vicinity of its lowest dipole-allowed electronic transition for different cavity settings, calculated at the \textsc{QED--LRCCSD--1--SD}/aug-cc-pVDZ level. Symbols represent explicitly calculated polarizability values, while solid lines show a corresponding analytical pole expansion. Grey: no cavity; blue: cavity polarized perpendicular to the bond; red: unpolarized cavity with the cavity axis along the bond. Top row (a--c): $\omega_c = 0.32\,E_h$, resonant with the $A\,^1\Pi \leftarrow X\,^1\Sigma^+$ transition; bottom row (d--f): $\omega_c = 0.38\,E_h$ (dotted lines: $\omega_c$). Columns: $\lambda = 0.02$, $0.05$, and $0.10$~a.u.}
    \label{co_dyn}
\end{figure*}

The effects of the \textsc{QED} coupling on dynamic polarizability are presented on the \ce{CO} molecule. Without a cavity, the lowest dipole-allowed transition of the \ce{CO} molecule is the $A\,^1\Pi \leftarrow X\,^1\Sigma^+$ excitation with an oscillator strength of $0.09$ per component and an excitation energy of $0.32$ $E_h$ at the \textsc{EOM--CCSD}/aug-cc-pVDZ level.
We consider the effect of two cavity frequencies: one resonant with this excitation ($\omega_c = 0.32\,E_h$), and one off-resonant ($\omega_c = 0.38\,E_h$). Since the $A\,^1\Pi$ state is doubly degenerate, with transition dipole moments perpendicular to the bond, we can also examine the effect of the cavity polarization. To this end, we compare a cavity with a single polarization parallel to the transition dipole moment of one of the degenerate components with an unpolarized cavity with modes parallel to both.
In addition, we vary the coupling strength ($\lambda = 0.02$, $0.05$, and $0.10$~a.u.). The frequency-dependent polarizabilities are computed on a 51-point grid inside the perturbing field frequency range of $\omega = 0.25$--$0.40\,E_h$ at the \textsc{QED--LRCC}/aug-cc-pVDZ level and are shown in Fig.~\ref{co_dyn}.

The main feature of the frequency scans is the location of the poles. Without a cavity, a single pole corresponding to the $A\,^1\Pi \leftarrow X\,^1\Sigma^+$ excitation is observed at $\omega=0.32$ $E_h$. In a cavity, the number and the location of the poles change due to excited-state Rabi splitting, in line with \textsc{QED} density-functional linear-response calculations.\cite{flick2019} In a cavity polarized along the transition dipole moment of one of the degenerate components, the degeneracy is lifted: a pair of polaritons appears below and above the original excitation, while the other component remains essentially at the original excitation energy. In contrast, in an unpolarized cavity, each component couples to its own mode, so that the two components are split in the same way, resulting in a single, degenerate polariton pair. This difference is best seen by comparing the red and blue curves in Fig.~\ref{co_dyn}(a)--(c).

\begin{figure}[ht!]
  \centering
  \includegraphics{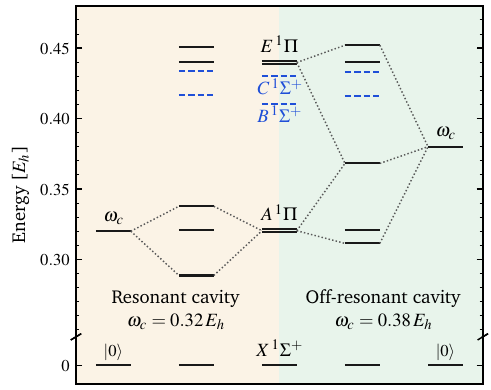}
  \caption{
Correlation diagram for \ce{CO} in a resonant ($\omega_c = 0.32\,E_h$, left) and an off-resonant ($\omega_c = 0.38\,E_h$, right) cavity with $\lambda= 0.1$ a.u. and polarization $\pmb{\varepsilon}$ perpendicular to the bond axis, calculated at the \textsc{QED--EOM--CCSD--1--SD}/aug-cc-pVDZ level (free molecule: \textsc{EOM--CCSD}/aug-cc-pVDZ). The excitation energies of the free molecule are shown in the center, the cavity mode on the outer left and right, and the resulting states in between. Dotted lines connect each polaritonic state with its main uncoupled contributions. Degenerate $\Pi$ states are drawn as double lines; the $\Pi$ component perpendicular to $\pmb{\varepsilon}$ does not couple and remains at the energy of the free molecule. Dashed lines represent the bright $B\,^1\Sigma^+$ and $C\,^1\Sigma^+$ states, which do not couple to the cavity because their transition dipole moments are parallel to the bond and thus perpendicular to $\pmb{\varepsilon}$. The ground state is shown below the axis break.}
    \label{fgr:co_diags}
\end{figure}

When the cavity frequency is resonant with a bright excitation, the polaritons are nearly equal mixtures of electronic and photonic excitations and, consequently, their energies are shifted most strongly, by about $\pm g_c$, from those of the uncoupled states.
If instead the cavity frequency is off-resonant with the electronic excitations, the resulting states are predominantly photonic or electronic, with their energies remaining close to those of the uncoupled systems. However, in real molecules with multiple electronic excited states, an off-resonant cavity mode can mix with several excited states at the same time, provided their transition dipole moments have a component along the cavity polarization.
This shows that a two-level description such as the Jaynes--Cummings model is not sufficient here: the cavity mode couples to several $\Pi$ states, most notably $A\,^1\Pi$ and $E\,^1\Pi$ (excitation energies $0.320$ $E_h$ and $0.440$ $E_h$; transition dipole moments along $\pmb{\varepsilon}$ 0.64 and 0.47 a.u., respectively), and the resulting photon-like state, which is mixed with both, lies below the cavity frequency. 
Fig.~\ref{fgr:co_diags} shows the corresponding correlation diagram for the polarized cavity, obtained from \textsc{QED--EOM--CC} calculations with the same settings as the frequency scan.

\begin{table*}[t]
\small
  \centering
  \caption{Polaritonic states of \ce{CO} for each panel of Fig.~\ref{co_dyn}: lower (LP) and upper (UP) polariton in the polarized and the unpolarized cavity, excitation energies $E$, oscillator strengths from the pole expansion of the linear-response polarizability ($f_\mathrm{LR}$, Eq.~\eqref{eq:sos_residues}) and from \textsc{QED--EOM--CC} ($f_\mathrm{EOM}$), and photonic weight $w_\mathrm{ph}$ of the \textsc{EOM} states. The values were calculated at the \textsc{QED--LRCCSD--1--SD} and \textsc{QED--EOM--CCSD--1--SD} levels, respectively, with the aug-cc-pVDZ basis set.}
  \label{tab:co_polaritons}
\begin{tabular}{llccc@{\hspace{2.2em}}ccc@{\hspace{2.2em}}c}
\toprule
 & & \multicolumn{3}{c}{polarized} & \multicolumn{3}{c}{unpolarized} & \\
\cmidrule(lr){3-5}\cmidrule(lr){6-8}
$\lambda$ & State & $E$ ($E_h$) & $f_\mathrm{LR}$ & $f_\mathrm{EOM}$ & $E$ ($E_h$) & $f_\mathrm{LR}$ & $f_\mathrm{EOM}$ & $w_\mathrm{ph}$ \\
\midrule
\multicolumn{9}{l}{$\omega_c = 0.32\,E_h$ (resonant), Fig.~\ref{co_dyn}(a--c)} \\
\addlinespace[2pt]
0.02 & LP & 0.3147 & 0.0512 & 0.0520 & 0.3148 & 0.1022 & 0.1038 & 0.55 \\
 & UP & 0.3249 & 0.0358 & 0.0365 & 0.3249 & 0.0717 & 0.0730 & 0.42 \\
0.05 & LP & 0.3055 & 0.0665 & 0.0674 & 0.3056 & 0.1320 & 0.1339 & 0.61 \\
 & UP & 0.3308 & 0.0240 & 0.0245 & 0.3308 & 0.0480 & 0.0491 & 0.35 \\
0.10 & LP & 0.2886 & 0.0861 & 0.0868 & 0.2890 & 0.1689 & 0.1703 & 0.68 \\
 & UP & 0.3377 & 0.0119 & 0.0124 & 0.3378 & 0.0239 & 0.0249 & 0.24 \\
\midrule
\multicolumn{9}{l}{$\omega_c = 0.38\,E_h$ (off-resonant), Fig.~\ref{co_dyn}(d--f)} \\
\addlinespace[2pt]
0.02 & LP & 0.3200 & 0.0875 & 0.0890 & 0.3200 & 0.1750 & 0.1780 & 0.00 \\
 & UP & 0.3793 & 0.0017 & 0.0017 & 0.3793 & 0.0034 & 0.0034 & 0.98 \\
0.05 & LP & 0.3181 & 0.0939 & 0.0955 & 0.3182 & 0.1870 & 0.1901 & 0.05 \\
 & UP & 0.3760 & 0.0080 & 0.0080 & 0.3760 & 0.0158 & 0.0158 & 0.90 \\
0.10 & LP & 0.3114 & 0.1121 & 0.1136 & 0.3118 & 0.2202 & 0.2231 & 0.20 \\
 & UP & 0.3681 & 0.0135 & 0.0133 & 0.3683 & 0.0264 & 0.0260 & 0.68 \\
\bottomrule
\end{tabular}
\end{table*}

Table~\ref{tab:co_polaritons} shows the excitation energies and the corresponding oscillator strengths as obtained from \textsc{QED--EOM--CC} and from a pole expansion of the polarizabilities in Fig.~\ref{co_dyn}. Within \textsc{QED--EOM--CC}, excitation energies are obtained using a Davidson procedure for the lowest eigenvalues of the \textsc{EOM} matrix, and oscillator strengths are obtained from the \textsc{EOM} transition density matrices constructed from the left- and right-hand eigenvectors.
Orbital relaxation was not included in these transition density matrices.
The table also lists the photonic weights of the polaritonic states $w_{\mathrm{ph}}$, obtained as the square of the coefficient of the photonic excitation in the respective \textsc{EOM} state. Details of the implementation are given in  Refs.~\citenum{monzel2024diagrams,monzel2026polaritonic_unpol}. 
In contrast, the linear response values were obtained by fitting the diagonal components of the polarizability separately to
\begin{equation}
  \alpha_{uu}(\omega) ={} \sum_{k=1}^{K} \frac{r_k^{(u)}}{p_k^{2} - \omega^{2}}
    + \frac{r_\mathrm{up}^{(u)}}{p_\mathrm{up}^{2} - \omega^{2}} + c_0^{(u)} + c_1^{(u)}\,\omega^{2} + c_2^{(u)}\,\omega^{4},
  \label{eq:sos_fit}
\end{equation}
where the sum runs over the $K$ poles in the frequency range shown in Fig.~\ref{co_dyn}, the additional pole $p_\mathrm{up}$ accounts for higher-lying states, and the polynomial describes the remaining background. Each point was weighted by $(1+0.05 |\alpha|)^{-1}$ so that the poles do not dominate the fit. The parameters obtained from the fit are given in the ESI$^\dag$ (Tables~S3 and S4), and the fitting procedure is included in the analysis notebook of the data repository.\cite{goger2026data}
The oscillator strengths are obtained from the residues as
\begin{equation}
  \begin{gathered}
  E_k = p_k, \qquad
  r_k^{(u)} = 2\,p_k\,\langle 0|\mu_{u}|k\rangle\langle k|\mu_{u}|0\rangle = f_k^{(u)}, \\
  f_k = \tfrac{1}{3}\bigl(f_k^{(x)} + f_k^{(y)} + f_k^{(z)}\bigr).
  \end{gathered}
  \label{eq:sos_residues}
\end{equation}
Only a single energy value is presented per polariton in Table~\ref{tab:co_polaritons}, since the poles of the linear-response function coincide with the \textsc{EOM} excitation energies; the fitted poles agree with the EOM values to within $6 \times 10^{-7}$ $E_h$. 
The oscillator strengths agree to within 4\%, which is in line with the known differences between \textsc{EOM} and \textsc{LRCC} oscillator strengths even without a cavity.\cite{koch1994sizeintensive,caricato2009difference,hampe2019transition,christiansen1998}

In conclusion, the formation of excited-state polaritons is reflected in additional poles of the ground-state dynamic polarizability. 
As expected from coupled-cluster response theory, these poles coincide with the polaritonic excitation energies obtained from \textsc{QED--EOM--CC} calculations, and their residues yield the oscillator strengths, so that the ground-state dynamic polarizability can be used to identify bright polaritonic states.

Before studying the static limit of the polarizability, we note that neither the \textsc{LRCC} method nor our \textsc{QED} extension in Eqs.~\eqref{LRCC_T}--\eqref{d_ia} includes the effects of orbital relaxation (\textit{i.e.}, the response of the \textsc{QED}--Hartree--Fock reference, including $\langle\pmb{\mu}\rangle$, to the field is neglected).\cite{LiebenthalRelaxed} 
Orbital relaxation can be important for static properties, in particular geometrical derivatives, as in geometry optimizations,\cite{Lexander} in which case analytic derivative theory is used instead of \textsc{LRCC}. 
However, orbital relaxation results in non-physical poles %in the spectrum of 
at the time-dependent Hartree--Fock excitation energies in
dynamic response properties; therefore it is often neglected for dynamic polarizabilities.\cite{nanda2018communication,KallayGauss_LRCC,o2007calculation} For consistency with %the \textsc{LRCC} method
dynamic results, the static polarizabilities reported below are also unrelaxed.

\subsection{Static Polarizability: Mean Value and Anisotropy}

In the strong-coupling regime, optical cavities primarily modify excited states, and polaritons are formed by hybridization between molecular excitations and the cavity field. The formation of excited-state polaritons, however, is reflected in the dynamic ground-state polarizability, as demonstrated in the previous section.
In contrast, changes in the ground state are much smaller and are mainly attributed to the dipole self-energy, which is partly compensated by the bilinear coupling.\cite{schnappinger2025molecular,QEDHF_pol,galego2019} Correlation, in particular electron--photon correlation, is essential for a quantitative description of these changes: for \ce{H2} at $\lambda = 0.1$~a.u., \textsc{QED--HF} overestimates the relative decrease of the mean polarizability by about a factor of four compared to \textsc{QED--FCI} ($-3.9\%$ vs.\ $-0.93\%$),\cite{zalialiutdinov2026fci} whereas \textsc{QED--LRCCSD--1--SD} gives $-1.17\%$ (Fig.~\ref{benchmark}).
Even such small changes in the magnitude and the anisotropy of molecular response functions can affect observable properties such as intermolecular interactions and long-range structure formation.\cite{cao2025cavity,haugland2021intermolecular,philbin2023} 
It is therefore important to examine how strong light--matter coupling affects the static polarizability.

In this section, we analyze the influence of strong light--matter coupling on the static polarizability using the water molecule as an example. The choice of this system is motivated by two reasons. First, the three principal components of the polarizability of a nonlinear triatomic molecule are generally different (unlike \ce{CO}), so the water molecule provides a simple system to analyze the effects of the polarization direction. Second, the polarizability anisotropy of water remains an active area of theoretical and experimental research, reflecting the central role of water in a wide range of chemical and biological processes.\cite{ge2017molecular}

\begin{figure}[h!]
  \centering
  \includegraphics{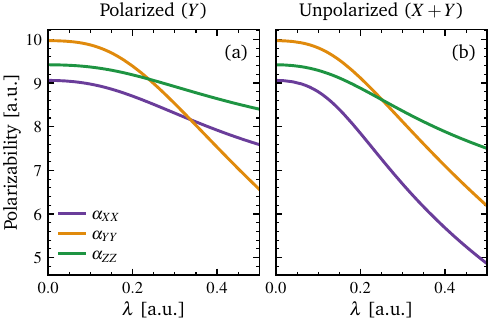}
  \caption{Diagonal components of the static polarizability tensor of \ce{H2O} (\textsc{QED--LRCCSD--1--SD}/aug-cc-pVTZ, $\omega_c = 0.42\,E_h$) as a function of the coupling strength for (a) a cavity polarized along $Y$ and (b) an unpolarized cavity with modes along $X$ and $Y$ (cavity axis along $Z$). $X$ is perpendicular to the molecular plane, $Y$ lies in the plane perpendicular to the $C_2$ axis, and $Z$ is along the $C_2$ axis.}
    \label{fgr:cavstr}
\end{figure}

\begin{figure}[h!]
  \centering
  \includegraphics{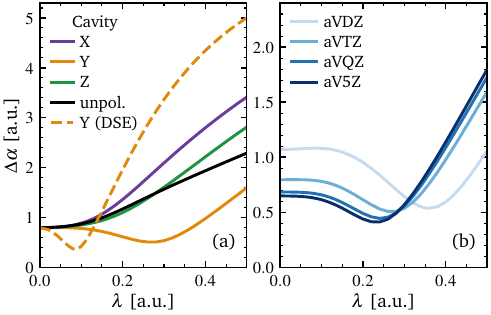}
  \caption{Static polarizability anisotropy $\Delta\alpha$ of \ce{H2O} ($\omega_c = 0.42\,E_h$) as a function of the coupling strength. (a) shows a cavity polarized along $X$, $Y$, or $Z$ and an unpolarized cavity (cavity axis along $Z$), \textsc{QED--LRCCSD--1--SD}/aug-cc-pVTZ; the dashed line shows a case for the cavity polarized along $Y$ with the dipole self-energy only (no bilinear coupling). (b) shows the convergence with the basis set (aug-cc-pVDZ to aug-cc-pV5Z) for the cavity polarized along $Y$.}
    \label{fgr:cavstr_aniso}
\end{figure}

The effects of the coupling strength, the basis set, and the polarization direction on the mean polarizability and its anisotropy are illustrated in Figs.~\ref{fgr:cavstr} and~\ref{fgr:cavstr_aniso}, respectively.  
As shown in Fig.~\ref{fgr:cavstr}(a), increasing the coupling strength leads to a
decrease in all three diagonal components of the polarizability, with the strongest decrease observed along the direction of the cavity polarization. The different anisotropy curves in Fig.~\ref{fgr:cavstr_aniso}(a) result from the different decrease of the tensor components. In the unpolarized cavity (Fig.~\ref{fgr:cavstr}(b)), the two components perpendicular to the cavity axis, which couple to the two modes, decrease more strongly (at $\lambda = 0.1$~a.u., $\alpha_{XX}$ by 2.9\% and $\alpha_{YY}$ by 1.7\%) than $\alpha_{ZZ}$ along the cavity axis (1.4\%).
Hence, an unpolarized cavity can be understood as two independent polarizations perpendicular to its axis,
and the anisotropy increases with the coupling strength (Fig.~\ref{fgr:cavstr_aniso}(a)) even in this case. The directional dependence of the decrease follows from the physics of the light--matter interaction as the coupling terms contain a %vectorial 
scalar product $\pmb{\varepsilon} \cdot \pmb{\mu}$ of the dipole moment with the field polarization. The overall decrease in the ground-state dipole polarizability with increasing coupling strength is in agreement with previous \textsc{QED--HF} results
reported in Ref.~\citenum{DePrinceQEDHF}. 

Figure~\ref{fgr:cavstr_aniso}(b) shows the basis-set dependence of the
polarizability anisotropy for a cavity polarized along the $Y$ axis. In agreement  with the literature,\cite{zalden2018molecular,ge2017molecular,QEDHF_pol} an accurate polarizability calculation requires a rather large basis set, with larger errors for the anisotropy. For a cavity polarized along $Y$, the anisotropy has a minimum at $\lambda = 0.24$~a.u., where it is reduced by about 37\% (from 0.65 to 0.41~a.u.\ with aug-cc-pV5Z), \textit{i.e.}\ a cavity oriented in such a way makes the polarizability of water considerably more isotropic in the orientation and the range shown. If only the dipole self-energy is included, $\alpha_{YY}$ decreases much faster (at  $\lambda = 0.1$~a.u., by 11\% compared with 1.0\% with the full \textsc{QED} Hamiltonian; aug-cc-pVTZ, Fig.~S1(c) of the ESI$^\dag$), so that the anisotropy (dashed line in Fig.~\ref{fgr:cavstr_aniso}(a)) reaches its minimum (0.37~a.u., compared with 0.51~a.u.\ at $\lambda = 0.26$~a.u.\ with the full Hamiltonian, aug-cc-pVTZ) already at $\lambda \approx 0.09$~a.u.\ and then rises steeply. At $\lambda = 0.1$~a.u., the bilinear coupling compensates 85\% of the decrease of $\bar\alpha$ caused by the dipole self-energy, similar to what was found for \ce{H2} by Zalialiutdinov and Solovyev.\cite{zalialiutdinov2026fci}

It is important to distinguish this ground-state modification of the
polarizability from the formation of polaritonic states, as this process occurs in the excited states in optical quantum cavities. To verify the nonresonant character of this effect, we varied the cavity frequency between $0.38$ and $0.46$~$E_h$ ($\lambda=0.1$ a.u., aug-cc-pVDZ). The resulting changes in both the magnitude and anisotropy of the polarizability were $0.12\%$ and $0.08\%$ throughout this frequency range (data not shown), despite the presence of electronic excitations that are resonant with the cavity in this range. This insensitivity highlights that the effects on the ground-state response are not associated with polariton formation in the excited states. 

It should also be highlighted that a renormalization of the coupling strength as a function of the cavity frequency was suggested in Ref.~\citenum{WelakuhRenorm} in order to account for the connection between the cavity volume and its resonant frequency ($\lambda \propto \sqrt{\omega_c}$ in a Fabry--P\'erot cavity). We do not include this renormalization here, as it does not affect the qualitative conclusions drawn from the present calculations.
 
\begin{figure}[!ht]
  \centering
      \includegraphics{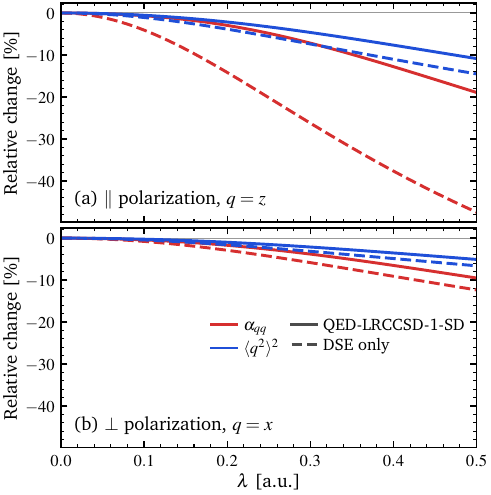}
  \caption{Contraction of the electron density and polarizability of a neon atom in a cavity polarized along $z$ ($\omega_c = 0.40\,E_h$, \textsc{QED--LRCCSD--1--SD}/aug-cc-pVQZ, static) as a function of the coupling strength $\lambda$, (a) parallel ($q = z$) and (b) perpendicular ($q = x$) to the polarization. Relative changes with respect to $\lambda = 0$ of the polarizability components $\alpha_{qq}$ are in red and of the squared second moments $\langle q^2\rangle^2$ of the (unrelaxed) \textsc{QED--CCSD--1--SD} electron density are in blue. Solid lines represent full \textsc{QED} Hamiltonian calculations. Dashed lines represent dipole self-energy only.}
  \label{Ne_coupling}
\end{figure}

Instead, the decrease in polarizability can be interpreted by studying the effect of the optical quantum cavity on the spatial extent of the electron density. In particular, the dipole self-energy only contains matter degrees of freedom and can therefore result in nonresonant effects. To minimize the energy contribution of the dipole self-energy, the molecular dipole fluctuation tends to decrease. This manifests itself as a contraction of the charge density. Polarizability is an extensive quantum-mechanical quantity that is proportional to a characteristic length scale to the fourth power for atoms and molecules.\cite{PRL_L4,goger2024four} To study the change in polarizability and size, the second moments $\langle x^2\rangle$, $\langle y^2\rangle$, and $\langle z^2\rangle$ of the electron density, squared to match this fourth power, of the neon atom -- chosen for its spherical symmetry in the absence of the cavity -- are shown together with the polarizability components as a function of the coupling strength in Fig.~\ref{Ne_coupling}. The cavity contracts the electron density and lowers the polarizability most strongly along the polarization direction: at a more realistic coupling strength of $\lambda = 0.1$~a.u., $\langle z^2\rangle$ decreases by 0.27\% and $\alpha_{zz}$ by 0.66\%, compared with 0.12\% and 0.42\% for $\langle x^2\rangle = \langle y^2\rangle$ and $\alpha_{xx} = \alpha_{yy}$. By plotting the polarizability together with the moments of the electron density, it can be confirmed that the qualitative statement connecting large polarizability with more extended electron cloud also holds in \textsc{QED}. With the dipole self-energy only, the density contracts more strongly ($\langle z^2\rangle$ by 0.55\%, $\langle x^2\rangle$ by 0.22\% at $\lambda = 0.1$~a.u.), and the polarizability decreases more ($\alpha_{zz}$ by 4.1\%, $\alpha_{xx}$ by 0.78\%). %
Quantitatively, however, the polarizability does not follow the size descriptor $\langle q^2\rangle^2$: with the dipole self-energy only, $\alpha_{zz}$ decreases considerably more than $\langle z^2\rangle^2$, and the bilinear coupling reduces the decrease of $\alpha_{zz}$ much more strongly than the contraction of the density. The connection between size and polarizability, in its simplest form, thus captures the trends but not the magnitude of the cavity effects, which underlines the need for correlated electronic-structure calculations.

\subsection{Cavity Effects on Raman Scattering Activities}

Changes in molecular polarizability and anisotropy can be directly related to experimentally accessible observables in quantum cavities through Raman spectroscopy.\cite{shalabney2015,delpino2015,benz2016,strashko2016raman,castagnola2026raman}
Within the polarizability theory of Placzek, the Raman scattering activity $I^{\mathrm{Raman}}$ of a normal mode vibration is related to the derivatives of the mean polarizability $\bar{\alpha}$ and polarizability anisotropy $\Delta \alpha $ with respect to the normal mode coordinate $Q$ as\cite{walter2020ab,pecul2002linear,porezag1996infrared,neugebauer2002coupled}
\begin{equation}
   I^{\mathrm{Raman}} = 45 \left(\frac{\partial \bar{\alpha}}{\partial Q}\right)^2 + 7 \left(\frac{\partial (\Delta \alpha)}{\partial Q}\right)^2 \; .
    \label{eq:Placzek}
\end{equation}
The Raman activities of the $\ce{CO}$, $\ce{N2}$ and $\ce{HF}$ molecules were calculated at their \textsc{CCSD}/aug-cc-pVTZ equilibrium geometries of the free molecules (\ce{N2} 1.0968, \ce{CO} 1.1288, \ce{HF} 0.9182~\AA), which were also used in the cavity, \textit{i.e.}\ the cavity-induced change of the bond length is neglected, using a seven-point finite difference formula with a step size of $0.001$~\AA. This level of theory provides values close to the ones found in Ref.~\citenum{pecul2002linear} calculated with significantly larger basis sets, and is therefore reliable to study the effects of cavity coupling. The calculations were performed both at zero frequency and a frequency that corresponds to a $351.1$ nm laser ($\omega_L = 0.1298\,E_h$) for the free molecules and molecules in optical quantum cavities at the \textsc{QED--LRCCSD--1--SD}/aug-cc-pVTZ level. The effect of the cavity coupling was examined in two orientations, with the light polarization vector parallel or perpendicular to the bond axes. The coupling strength was set to $\lambda=0.05$~a.u. and the cavity frequency to $\omega_c = 0.15\,E_h$ for the values in Table~\ref{tab:raman}. Raman activities for $\omega_c = 0.10$, $0.15$, and $0.20\,E_h$ and $\lambda = 0.01$, $0.05$, and $0.10$~a.u.\ are given in the ESI$^\dag$ (Table~S5, Figs.~S2 and S3), and all underlying polarizabilities are available in the data repository.\cite{goger2026data}

\begin{table*}[h!]
\small
\caption{Bond-length derivatives of the isotropic polarizability $\partial_Q\bar{\alpha}$, polarizability anisotropy $\partial_Q(\Delta\alpha)$, and Raman activity $I^{\mathrm{Raman}}$ for \ce{N2}, \ce{CO}, and \ce{HF}. The quantities are reported for both static ($\omega=0$) and dynamic ($\omega=\omega_L$) polarizabilities, with and without coupling to the cavity mode (parallel $\parallel$ or perpendicular $\perp$ to the bond axis), calculated at the \textsc{QED--LRCCSD--1--SD}/aug-cc-pVTZ level with $\omega_c = 0.15\,E_h$ and $\lambda = 0.05$~a.u. The polarizability derivatives are presented in atomic units ($a_0^2$) and the Raman activity is presented in $\mathring{\text{A}}^4 \mathrm{amu}^{-1}$.}
\label{tab:raman}
\centering
\begin{tabular}{llcccccc}
\toprule & & \multicolumn{3}{c}{Static ($\omega=0$)} & \multicolumn{3}{c}{Dynamic ($\omega=\omega_L$)} \\
\cmidrule(lr){3-5} \cmidrule(lr){6-8} Molecule & Quantity & No cavity & Cavity ($\parallel$) & Cavity ($\perp$) & No cavity & Cavity ($\parallel$) & Cavity ($\perp$) \\
\midrule
\multirow{3}{*}{\ce{N2}} & $\partial_Q\bar{\alpha}$ & 5.652 & 5.612 & 5.635 & 6.125 & 7.051 & 6.319 \\
 & $\partial_Q(\Delta\alpha)$ & 6.738 & 6.659 & 6.728 & 7.335 & 10.156 & 6.991 \\
 & $I$ & 19.66 & 19.35 & 19.55 & 23.13 & 33.14 & 23.95 \\
\addlinespace
\multirow{3}{*}{\ce{CO}} & $\partial_Q\bar{\alpha}$ & 5.619 & 5.620 & 5.616 & 6.289 & 7.568 & 6.498 \\
 & $\partial_Q(\Delta\alpha)$ & 9.154 & 9.156 & 9.141 & 10.055 & 13.892 & 9.395 \\
 & $I$ & 22.96 & 22.97 & 22.92 & 28.45 & 44.93 & 28.80 \\
\addlinespace
\multirow{3}{*}{\ce{HF}} & $\partial_Q\bar{\alpha}$ & 2.829 & 2.818 & 2.821 & 3.075 & 3.279 & 3.104 \\
 & $\partial_Q(\Delta\alpha)$ & 4.507 & 4.495 & 4.504 & 4.823 & 5.463 & 4.742 \\
 & $I$ & 41.15 & 40.86 & 40.98 & 48.20 & 56.76 & 48.41 \\
\bottomrule
\end{tabular}
\end{table*}

The values in Table~\ref{tab:raman} show that the introduction of molecules into quantum cavities can influence Raman activities even if the cavity mode is not resonant with any molecular transition. The static activities change by less than 2\%, which is consistent with our previous findings showing that the effect of strong coupling on the polarizability of the ground state depends only weakly on the frequency of the cavity. In contrast, dynamic activities with a cavity polarized along the bond increase by 18\% (\ce{HF}) to 58\% (\ce{CO}); with the cavity perpendicular to the bond, they increase by less than 4\%. The relatively large shifts in the numbers of Table~\ref{tab:raman} are observed partly because $\omega_L$ lies only $0.02\,E_h$ below $\omega_c$, close to the photon-like pole of the dynamic polarizability (Sect.~\ref{sec:resonance_raman}).
No clear trend can be identified in the changes of the static Raman activities induced by strong coupling. This absence of a trend is not surprising, since the polarizability anisotropy can change non-monotonically with the coupling strength (\textit{cf.} Figs.~\ref{fgr:cavstr}--\ref{fgr:cavstr_aniso}), making the resulting changes in its nuclear-coordinate derivative difficult to anticipate.

Nevertheless, the derivative of the static mean polarizability with respect to the bond length can be interpreted based on the connections between molecular size and polarizability. Generally, polarizability increases with increasing bond length of diatomic molecules around the equilibrium, because a more compact molecular structure is less polarizable. At the same time, strong light--matter coupling also results in a contraction of the molecular charge density, hence increasing the coupling strength also decreases the polarizability. %This leads to the contribution of the mean polarizability derivative term to the Raman activity roughly quadratically decreasing with the coupling strength. 
The contribution of the mean polarizability derivative to the Raman activity is therefore expected to decrease roughly quadratically with the coupling strength, which holds for \ce{N2} and \ce{HF} but not for \ce{CO} with the cavity along the bond (Table~\ref{tab:raman}).
%These effects are seemingly independent of each other, which is manifested in the derivatives of the individual curves approximately being independent of the coupling strength. 

\begin{figure}[h!]
  \centering
  \includegraphics{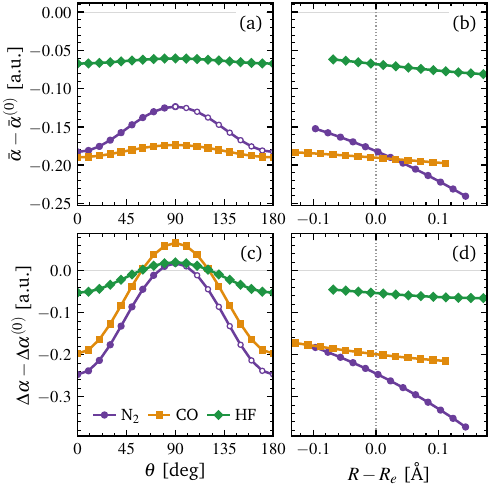}
  \caption{Change of the mean static polarizability $\bar{\alpha}$ (top) and of the anisotropy $\Delta\alpha$ (bottom) of \ce{N2}, \ce{CO}, and \ce{HF} in a cavity ($\omega_c = 0.15\,E_h$, $\lambda = 0.10$~a.u., \textsc{QED--LRCCSD--1--SD}/aug-cc-pVTZ) with respect to the free molecule at the same geometry, in atomic units. (a, c) show rotation as a function of the angle $\theta$ between the cavity polarization and the bond at the equilibrium bond length $R_e$; for \ce{N2}, $90^\circ < \theta \le 180^\circ$ follows from $\theta \to 180^\circ - \theta$ (open symbols). (b, d) show vibration as a function of the bond length $R - R_e$ with the cavity polarized along the bond.}
  \label{bond_derivative}
\end{figure}

For a molecule coupled to a cavity, three additional parameters are relevant for calculating Raman spectra: the orientation of the molecule, the frequency of the cavity (in particular its relation to the exciting laser frequency), and the coupling strength. The effect of orientation on the mean polarizability and the polarizability anisotropy is shown in Fig.~\ref{bond_derivative}(a) and (c) and compared with the effect of the vibration in panels (b) and (d). Rotation and bond-length scans for all nine combinations of $\omega_c = 0.10$, $0.15$, $0.20\,E_h$ and $\lambda = 0.01$, $0.05$, $0.10$~a.u.\ are available in the data repository.\cite{goger2026data} In all cases, the rotational plot has an extremum at $90^\circ$, whereas the vibrational plot changes monotonically. This difference can be understood by considering that the 
%rotational effect enters through the dot product of the dipole fluctuations and the cavity polarization 
orientation enters through the squared projection of the dipole fluctuations onto the cavity polarization
and is therefore symmetric, whereas the magnitude of the dipole fluctuation shrinks monotonically as the molecule is compressed. More importantly, the change of the polarizability parameters with respect to rotation is comparable to the change with respect to vibration. This also highlights a shortcoming of Eq.~\eqref{eq:Placzek}: it assumes freely rotating molecules, whereas in a cavity the polarizability itself depends on the orientation. %In agreement with our numbers, 
Consistent with this, orientation-dependent ground-state energies and cavity-induced reorientation were also reported previously with \textsc{QED--CC} and \textsc{QED--DFT},\cite{Lexander,liebenthal2024orientation} and the rotation of molecules in infrared cavities was treated explicitly in Refs.~\citenum{szidarovszky2021nonadiabatic} and~\citenum{szidarovszky2023rovibrational}. In general, a complete theory of Raman activity in quantum cavities will require a state-resolved rovibrational analysis, which is outside the scope of this work.

\subsection{Resonance Raman Scattering in Optical Cavities}
\label{sec:resonance_raman}
\begin{figure}[!t]
  \centering
   \includegraphics{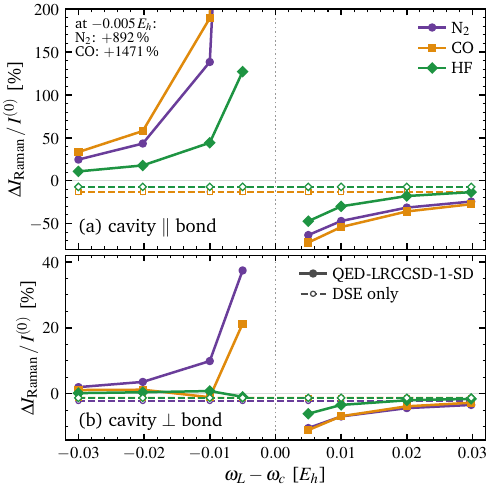}
  \caption{Change of the dynamic Raman activity ($\omega_L = 0.1298\,E_h$, 351.1~nm) of \ce{N2}, \ce{CO}, and \ce{HF} relative to the free molecule as a function of the detuning $\omega_L - \omega_c$ ($\lambda = 0.05$~a.u., \textsc{QED--LRCCSD--1--SD}/aug-cc-pVTZ), with the cavity polarized (a) parallel and (b) perpendicular to the bond. Solid lines and filled symbols represent full \textsc{QED} calculations; dashed lines and open symbols represent dipole self-energy only calculations. In (a), the values of \ce{N2} and \ce{CO} at $\omega_L - \omega_c = -0.005\,E_h$ ($+892$ and $+1471\%$) lie above the plotted range.}
  \label{fgr:resonance_raman}
\end{figure}

The increase of the dynamic Raman activities in Table~\ref{tab:raman} suggests a pre-resonance enhancement by the photon-like pole of the dynamic polarizability close to $\omega_c$. To test this, the cavity frequency was varied around the laser frequency.
Fig.~\ref{fgr:resonance_raman} shows the dynamic Raman activities of \ce{N2}, \ce{CO}, and \ce{HF} relative to the free molecule at $\lambda = 0.05$~a.u.\ as a function of the cavity--laser detuning $\omega_L - \omega_c$ ($\omega_c = 0.10$--$0.16\,E_h$; see also Table~S6 and Fig.~S4 of the ESI$^\dag$). With the cavity polarized along the bond, Raman activities increase when $\omega_c$ approaches $\omega_L$ from above, by factors of 10 (\ce{N2}), 16 (\ce{CO}), and 2.3 (\ce{HF}) at $\omega_L - \omega_c = -0.005\,E_h$, and they are reduced by 47--72\% when $\omega_c$ lies just below $\omega_L$. 
At $|\omega_L - \omega_c| = 0.03\,E_h$, the changes are $+11$ to $+33\%$ and $-13$ to $-27\%$, respectively. With the cavity perpendicular to the bond, the effects are much smaller (at most $+37\%$ for \ce{N2}). If only the dipole self-energy is included and the bilinear coupling is neglected, the Raman activities do not depend on $\omega_c$ and decrease by 7--13\% (parallel) and 1--2\% (perpendicular). The enhancement is therefore caused by the photon-like pole of the dynamic polarizability, which arises from the bilinear light--matter coupling, and not by the dipole self-energy, and hence a proper description of light--matter correlation is essential for describing it.
When comparing with experimental results, two approximations must be kept in mind. First, since cavity losses are neglected, the response diverges when $\omega_L$ coincides with the photon-like pole close to $\omega_c$. In a real, lossy cavity, the finite linewidth of the cavity mode would damp this divergence. Second, the \textsc{LRCC} theory as presented here also ignores the finite lifetime of the electronic excitation, which would further reduce the Raman activity near poles. Nevertheless, the appearance of a photon-like pole that can be tuned via the cavity frequency can open up different experimental realizations of enhanced Raman spectroscopy.

\section*{Conclusions}

In this work, we have developed the quantum electrodynamical extension of the linear-response coupled-cluster theory to study the effects of strong light--matter coupling in optical quantum cavities on the dipole--dipole polarizability. It was shown that the cavity and polaritonic excitations are directly observable in the spectrum of the dynamic polarizability. The ground-state polarizability is also altered by the strong coupling through the dipole self-energy, resulting in a decrease in polarizability due to the contraction of the charge density. Calculations including only the dipole self-energy show that this decrease is partly compensated by the bilinear coupling, which is therefore important even off resonance. The anisotropy of the dipole--dipole polarizability tensor can also be controlled by the geometry of the optical cavity. These changes, coupled with their nuclear position derivatives, manifest in modified Raman scattering activities. In the static limit, these changes are small, but tuning the cavity close to the laser frequency brings the photon-like polariton into pre-resonance and enhances the Raman activities up to an order of magnitude in the absence of cavity losses, an effect absent with the dipole self-energy alone. The \textsc{QED--LRCC} method presented in this work enables correlated calculations of cavity-induced changes in molecular response properties and provides \textit{ab initio} references relevant to excited-state light--matter coupling and orientation-dependent polaritonic phenomena.

\section*{Author contributions}
\textbf{Szabolcs G\'oger:} Conceptualization, Methodology, Software, Investigation, Formal analysis, Visualization, Funding acquisition, Writing -- original draft.
\textbf{Laurenz Monzel:} Software, Methodology, Writing -- review \& editing.
\textbf{Stella Stopkowicz:} Conceptualization, Supervision, Funding acquisition, Project administration, Writing -- review \& editing.

\section*{Conflicts of interest}
There are no conflicts to declare.

\section*{Data availability}
All data shown in this publication, additional Raman scattering calculations not shown here (rotation and bond-length scans for further cavity frequencies and coupling strengths), and a Jupyter notebook that reproduces all figures and tables from these data are available in the Zenodo repository at \url{https://doi.org/10.5281/zenodo.25197488}.\cite{goger2026data}

\section*{Acknowledgements}
The authors thank Dr. Marios-Petros Kitsaras for helpful discussions. This project has received funding from the European Union’s Horizon Europe research and innovation programme under the Marie Sk\l{}odowska-Curie Grant Agreement No 101208361 and from the Deutsche Forschungsgemeinschaft (DFG, German Research Foundation) Project-ID 429529648 TRR 306 QuCoLiMa (“Quantum Cooperativity of Light and Matter”).
\par\smallskip\noindent\includegraphics[width=0.6\linewidth]{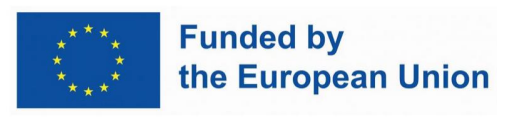}\par   % inline, not a float

%%%END OF MAIN TEXT%%%

\FloatBarrier          % all figures and tables are placed before the reference list
\balance

%%%REFERENCES%%%
\bibliography{refs}
\bibliographystyle{rsc}

\end{document}

\begin{center}

{\Large\bf
Molecular Polarizabilities and Raman Activities in Optical Cavities from Linear-Response Coupled-Cluster Theory\newline\newline
--Supplementary Information--
}

\vspace{2cm}

{\large 
    Szabolcs G\'oger$^{*a}$, 
    Laurenz Monzel$^a$, 
    Stella Stopkowicz$^{*a,b}$
}\\[2ex]

\end{center}
$^a$ Saarland University, Department of
Chemistry, Physical and Theoretical Chemistry, 66123
Saarbrücken, Germany
 \\
$^b$ Hylleraas Centre for Quantum Molecular Sciences, Department of Chemistry, University of Oslo, N-0315 Oslo, Norway

$^*$ Corresponding authors
   
\vfill

\begin{tabbing}
Date: \hspace*{2cm} \= \today \\
\end{tabbing}

\newpage
\doublespacing

\section{Left-hand Response Inhomogeneity Intermediates}

%%%%%%%%%%%%%%%%%%%%%%%%%%%%%%%%%%%%%%%%%%%%%%%%%%%%%%%%%%%%%%%%%%%%%%%%%%%%%%%
%%%%%%%%%%%%%%%%%%%%%%%%%%%%%%%%%%%%%%%%%%%%%%%%%%%%%%%%%%%%%%%%%%%%%%%%%%%%%%%
%%%%%%%%%%%%%%%%%%%%%%%%%%%%%%%%%%%%%%%%%%%%%%%%%%%%%%%%%%%%%%%%%%%%%%%%%%%%%%%
%%%%%%%%%%%%%%%%%%%%%%%%%%%%%%%%%%%%%%%%%%%%%%%%%%%%%%%%%%%%%%%%%%%%%%%%%%%%%%%
\begin{table}[H]
\singlespacing
\caption{Field derivatives at fixed $\Lambda$ of the intermediates entering the inhomogeneous terms of the left-hand response equations (Table~2 of the main text). Terms containing $\bar{\lambda}$ belong to the homogeneous part of the equations and are not included.}
\label{Table:interns_left}
\centering
\small
\renewcommand{\arraystretch}{1.15}
\begin{tabular}{@{}>{$}l<{$}@{\;}>{$}c<{$}@{\;}>{$}l<{$}@{}}
\toprule
\bar{\tau}_{abij} & = & P(ab) \bar{t}_{ai} t_{bj} + P(ab) t_{ai} \bar{t}_{bj} + \bar{t}_{abij} \\
\bar{\eta}^{\alpha}_{ai} & = & \bar{t}^{\alpha}_{ai} + \bar{t}^{\alpha} t_{ai} + t^{\alpha} \bar{t}_{ai} \\
\tilde{\mathcal{F}}_{ia} & = & -\mu_{ia} + \bar{t}_{em} \langle im||ae\rangle + \bar{t}^{\beta} \mu^{\beta}_{ia} \\
\tilde{\mathcal{F}}_{ab} & = & -\mu_{ab} + \mu_{mb} t_{am} - f_{mb} \bar{t}_{am} + \langle am||be\rangle \bar{t}_{em} - \tfrac{1}{2} \langle mn||be\rangle \bar{\tau}_{aemn} + \bar{t}^{\beta} \mu^{\beta}_{ab} - \bar{\eta}^{\beta}_{am} \mu^{\beta}_{mb} \\
\tilde{\mathcal{F}}_{ij} & = & -\mu_{ij} - \mu_{ie} t_{ej} + f_{ie} \bar{t}_{ej} + \langle im||je\rangle \bar{t}_{em} + \tfrac{1}{2} \langle im||ef\rangle \bar{\tau}_{efjm} + \bar{t}^{\beta} \mu^{\beta}_{ij} + \bar{\eta}^{\beta}_{ej} \mu^{\beta}_{ie} \\
\tilde{\mathcal{W}}_{abcd} & = & -P(ab) \langle am||cd\rangle \bar{t}_{bm} + \tfrac{1}{2} \langle mn||cd\rangle \bar{\tau}_{abmn} \\
\tilde{\mathcal{W}}_{ijkl} & = & P(kl) \langle ij||ke\rangle \bar{t}_{el} + \tfrac{1}{2} \langle ij||ef\rangle \bar{\tau}_{efkl} \\
\tilde{\mathcal{W}}_{ciab} & = & -\langle mi||ab\rangle \bar{t}_{cm} \\
\tilde{\mathcal{W}}_{ijka} & = & -\langle ij||ae\rangle \bar{t}_{ek} \\
\tilde{\mathcal{W}}_{iabj} & = & \langle ai||fb\rangle \bar{t}_{fj} - \mathcal{W}_{nijb} \bar{t}_{an} - \tilde{\mathcal{W}}_{nijb} t_{an} + \langle in||bf\rangle \bar{t}_{afjn} + \mu^{\beta}_{ib} \bar{t}^{\beta}_{aj} \\
\tilde{\mathcal{W}}_{abci} & = & \tilde{\mathcal{F}}_{mc} t_{abim} + \mathcal{F}_{mc} \bar{t}_{abim} + \tilde{\mathcal{W}}_{abce} t_{ei} + \mathcal{W}_{abce} \bar{t}_{ei} - \tfrac{1}{2} \bar{\tau}_{abmn} \langle mn||ic\rangle \\
 & - & P(ab) \langle bm||ce\rangle \bar{t}_{aeim} - P(ab) \tilde{\mathcal{W}}'_{mbci} t_{am} - P(ab) \mathcal{W}'_{mbci} \bar{t}_{am} + P(ab) \mu^{\beta}_{ac} \bar{t}^{\beta}_{bi} - \mu^{\beta}_{mc} \bar{t}^{\beta}_{abmi} \\
\tilde{\mathcal{W}}_{kaij} & = & \tilde{\mathcal{F}}_{ke} t_{eaij} + \mathcal{F}_{ke} \bar{t}_{eaij} + \tilde{\mathcal{W}}_{mkij} t_{am} + \mathcal{W}_{mkij} \bar{t}_{am} + P(ij) \langle km||ie\rangle \bar{t}_{aejm} \\
 & + & P(ij) \tilde{\mathcal{W}}'_{kaej} t_{ei} + P(ij) \mathcal{W}'_{kaej} \bar{t}_{ei} - \tfrac{1}{2} \bar{\tau}_{efij} \langle ak||ef\rangle + P(ij) \mu^{\beta}_{ki} \bar{t}^{\beta}_{aj} + \mu^{\beta}_{ke} \bar{t}^{\beta}_{eaij} \\
\tilde{\mathcal{W}}'_{iabj} & = & \langle in||bf\rangle \bar{t}_{afjn} + \mu^{\beta}_{ib} \bar{t}^{\beta}_{aj} \\
\tilde{\mathcal{D}}^{\alpha} & = & \mu^{\alpha}_{me} \bar{t}_{em} \\
\tilde{\mathcal{D}}^{\alpha\beta} & = & \mu^{\alpha}_{me} \bar{t}^{\beta}_{em} \\
\tilde{\mathcal{D}}^{\alpha}_{ab} & = & -\mu^{\alpha}_{mb} \bar{t}_{am} \\
\tilde{\mathcal{D}}^{\alpha\beta}_{ab} & = & -\mu^{\alpha}_{mb} \bar{t}^{\beta}_{am} \\
\tilde{\mathcal{D}}^{\alpha}_{ij} & = & \mu^{\alpha}_{ie} \bar{t}_{ej} \\
\tilde{\mathcal{D}}^{\alpha\beta}_{ij} & = & \mu^{\alpha}_{ie} \bar{t}^{\beta}_{ej} \\
\tilde{\mathcal{D}}^{\alpha}_{ai} & = & \mu^{\alpha}_{ae} \bar{t}_{ei} - \tilde{\mathcal{D}}^{\alpha}_{mi} t_{am} - \mathcal{D}^{\alpha}_{mi} \bar{t}_{am} + \mu^{\alpha}_{me} \bar{t}_{eami} \\
\tilde{\mathcal{D}}^{\alpha\beta}_{ai} & = & \tilde{\mathcal{D}}^{\alpha}_{ae} t^{\beta}_{ei} + \mathcal{D}^{\alpha}_{ae} \bar{t}^{\beta}_{ei} - \tilde{\mathcal{D}}^{\alpha}_{mi} t^{\beta}_{am} - \mathcal{D}^{\alpha}_{mi} \bar{t}^{\beta}_{am} + \mu^{\alpha}_{me} \bar{t}^{\beta}_{eami} \\
\tilde{\mathcal{F}}^{\alpha}_{ia} & = & \langle mi||ea\rangle \bar{t}^{\alpha}_{em} \\
\tilde{\mathcal{F}}^{\alpha}_{ab} & = & -\tilde{\mathcal{F}}_{mb} t^{\alpha}_{am} - \mathcal{F}_{mb} \bar{t}^{\alpha}_{am} - \tilde{\mathcal{F}}^{\alpha}_{mb} t_{am} - \mathcal{F}^{\alpha}_{mb} \bar{t}_{am} + \langle am||be\rangle \bar{t}^{\alpha}_{em} - \tfrac{1}{2} \langle km||be\rangle \bar{t}^{\alpha}_{aekm} \\
\tilde{\mathcal{F}}^{\alpha}_{ij} & = & \tilde{\mathcal{F}}_{ie} t^{\alpha}_{ej} + \mathcal{F}_{ie} \bar{t}^{\alpha}_{ej} + \tilde{\mathcal{F}}^{\alpha}_{ie} t_{ej} + \mathcal{F}^{\alpha}_{ie} \bar{t}_{ej} + \langle im||je\rangle \bar{t}^{\alpha}_{em} + \tfrac{1}{2} \langle in||ef\rangle \bar{t}^{\alpha}_{efjn} \\
\tilde{\mathcal{W}}^{\alpha}_{abcd} & = & -P(ab) \tilde{\mathcal{W}}_{amcd} t^{\alpha}_{bm} - P(ab) \mathcal{W}_{amcd} \bar{t}^{\alpha}_{bm} + \tfrac{1}{2} \langle mn||cd\rangle \bar{t}^{\alpha}_{abmn} \\
\tilde{\mathcal{W}}^{\alpha}_{ijkl} & = & P(kl) \tilde{\mathcal{W}}_{ijke} t^{\alpha}_{el} + P(kl) \mathcal{W}_{ijke} \bar{t}^{\alpha}_{el} + \tfrac{1}{2} \langle ij||ef\rangle \bar{t}^{\alpha}_{efkl} \\
\tilde{\mathcal{W}}^{\alpha}_{iabj} & = & \tilde{\mathcal{W}}_{aieb} t^{\alpha}_{ej} + \mathcal{W}_{aieb} \bar{t}^{\alpha}_{ej} - \tilde{\mathcal{W}}_{nijb} t^{\alpha}_{an} - \mathcal{W}_{nijb} \bar{t}^{\alpha}_{an} + \langle in||bf\rangle \bar{t}^{\alpha}_{afjn} \\
\tilde{\mathcal{W}}^{\alpha}_{abci} & = & -\tilde{\mathcal{F}}_{mc} t^{\alpha}_{abmi} - \mathcal{F}_{mc} \bar{t}^{\alpha}_{abmi} - \tilde{\mathcal{F}}^{\alpha}_{mc} t_{abmi} - \mathcal{F}^{\alpha}_{mc} \bar{t}_{abmi} + \tilde{\mathcal{W}}_{abce} t^{\alpha}_{ei} \\
 & + & \mathcal{W}_{abce} \bar{t}^{\alpha}_{ei} + P(ab) \tilde{\mathcal{W}}_{amce} t^{\alpha}_{ebmi} + P(ab) \mathcal{W}_{amce} \bar{t}^{\alpha}_{ebmi} \\
 & - & P(ab) \tilde{\mathcal{W}}_{mbci} t^{\alpha}_{am} - P(ab) \mathcal{W}_{mbci} \bar{t}^{\alpha}_{am} - \tfrac{1}{2} \tilde{\mathcal{W}}_{mnic} t^{\alpha}_{abmn} - \tfrac{1}{2} \mathcal{W}_{mnic} \bar{t}^{\alpha}_{abmn} \\
\tilde{\mathcal{W}}^{\alpha}_{kaij} & = & \tilde{\mathcal{F}}_{ke} t^{\alpha}_{eaij} + \mathcal{F}_{ke} \bar{t}^{\alpha}_{eaij} + \tilde{\mathcal{F}}^{\alpha}_{ke} t_{eaij} + \mathcal{F}^{\alpha}_{ke} \bar{t}_{eaij} + \tilde{\mathcal{W}}_{mkij} t^{\alpha}_{am} + \mathcal{W}_{mkij} \bar{t}^{\alpha}_{am} + P(ij) \tilde{\mathcal{W}}_{kmie} t^{\alpha}_{eamj} \\
 & + & P(ij) \mathcal{W}_{kmie} \bar{t}^{\alpha}_{eamj} + P(ij) \tilde{\mathcal{W}}_{kaej} t^{\alpha}_{ei} + P(ij) \mathcal{W}_{kaej} \bar{t}^{\alpha}_{ei} - \tfrac{1}{2} \tilde{\mathcal{W}}_{akef} t^{\alpha}_{efij} - \tfrac{1}{2} \mathcal{W}_{akef} \bar{t}^{\alpha}_{efij} \\
\tilde{\mathcal{G}}_{ab} & = & -\tfrac{1}{2} \bar{t}_{aemn} \lambda_{ebmn} + \bar{t}^{\beta}_{an} \lambda^{\beta}_{bn} - \tfrac{1}{2} \bar{t}^{\beta}_{aemn} \lambda^{\beta}_{ebmn} \\
\tilde{\mathcal{G}}_{ij} & = & \tfrac{1}{2} \bar{t}_{efmj} \lambda_{efmi} + \bar{t}^{\beta}_{fj} \lambda^{\beta}_{fi} + \tfrac{1}{2} \bar{t}^{\beta}_{efmj} \lambda^{\beta}_{efmi} \\
\tilde{\mathcal{G}}^{\alpha}_{ab} & = & -\tfrac{1}{2} \bar{t}_{aemn} \lambda^{\alpha}_{ebmn} \\
\tilde{\mathcal{G}}^{\alpha}_{ij} & = & \tfrac{1}{2} \bar{t}_{efmj} \lambda^{\alpha}_{efmi} \\
\tilde{\mathcal{G}}_{ai} & = & \lambda^{\beta}_{em} \bar{t}^{\beta}_{eami} - \bar{t}^{\beta}_{am} \mathcal{G}^{\beta}_{mi} - t^{\beta}_{am} \tilde{\mathcal{G}}^{\beta}_{mi} - \bar{t}^{\beta}_{ei} \mathcal{G}^{\beta}_{ae} - t^{\beta}_{ei} \tilde{\mathcal{G}}^{\beta}_{ae} \\
\tilde{\mathcal{G}}^{\alpha} & = & \tfrac{1}{4} \bar{t}^{\alpha}_{efmn} \lambda_{efmn} \\
\tilde{\mathcal{G}}^{\alpha\beta} & = & \tfrac{1}{4} \lambda^{\alpha}_{efmn} \bar{t}^{\beta}_{efmn} \\
\bottomrule
\end{tabular}
\end{table}

\begin{table}[!ht]
\caption{Ground-state intermediates entering Table~\ref{Table:interns_left} and Table~2 of the main text. Intermediates that do not appear explicitly in these tables are listed to define their derivatives in Table~\ref{Table:interns_left}.}
\label{Table:interns}
\centering
\small
\renewcommand{\arraystretch}{1.15}
\begin{tabular}{@{}>{$}l<{$}@{\;}>{$}c<{$}@{\;}>{$}l<{$}@{}}
\toprule
\tau_{abij} & = & P(ab) t_{ai} t_{bj} + t_{abij} \\
\eta^{\alpha}_{ai} & = & t^{\alpha}_{ai} + t^{\alpha} t_{ai} \\
\mathcal{F}_{ia} & = & f_{ia} + \langle im||ae\rangle t_{em} + t^{\beta} \mu^{\beta}_{ia} \\
\mathcal{F}_{ab} & = & f_{ab} - f_{mb} t_{am} + \langle am||be\rangle t_{em} - \tfrac{1}{2} \langle mn||be\rangle \tau_{aemn} + t^{\beta} \mu^{\beta}_{ab} - \eta^{\beta}_{am} \mu^{\beta}_{mb} \\
\mathcal{F}_{ij} & = & f_{ij} + f_{ie} t_{ej} + \langle im||je\rangle t_{em} + \tfrac{1}{2} \langle im||ef\rangle \tau_{efjm} + t^{\beta} \mu^{\beta}_{ij} + \eta^{\beta}_{ej} \mu^{\beta}_{ie} \\
\mathcal{W}_{abcd} & = & \langle ab||cd\rangle - P(ab) \langle am||cd\rangle t_{bm} + \tfrac{1}{2} \langle mn||cd\rangle \tau_{abmn} \\
\mathcal{W}_{ijkl} & = & \langle ij||kl\rangle + P(kl) \langle ij||ke\rangle t_{el} + \tfrac{1}{2} \langle ij||ef\rangle \tau_{efkl} \\
\mathcal{W}_{ciab} & = & \langle ab||ci\rangle - \langle mi||ab\rangle t_{cm} \\
\mathcal{W}_{ijka} & = & \langle ij||ka\rangle - \langle ij||ae\rangle t_{ek} \\
\mathcal{W}_{iabj} & = & \langle ia||bj\rangle + \langle ai||fb\rangle t_{fj} - \mathcal{W}_{nijb} t_{an} + \langle in||bf\rangle t_{afjn} + \mu^{\beta}_{ib} t^{\beta}_{aj} \\
\mathcal{W}_{abci} & = & \langle ab||ci\rangle + \mathcal{F}_{mc} t_{abim} + \mathcal{W}_{abce} t_{ei} - \tfrac{1}{2} \tau_{abmn} \langle mn||ic\rangle \\
 & - & P(ab) \langle bm||ce\rangle t_{aeim} - P(ab) \mathcal{W}'_{mbci} t_{am} + P(ab) \mu^{\beta}_{ac} t^{\beta}_{bi} - \mu^{\beta}_{mc} t^{\beta}_{abmi} \\
\mathcal{W}_{kaij} & = & \langle ij||ka\rangle + \mathcal{F}_{ke} t_{eaij} + \mathcal{W}_{mkij} t_{am} + P(ij) \langle km||ie\rangle t_{aejm} \\
 & + & P(ij) \mathcal{W}'_{kaej} t_{ei} - \tfrac{1}{2} \tau_{efij} \langle ak||ef\rangle + P(ij) \mu^{\beta}_{ki} t^{\beta}_{aj} + \mu^{\beta}_{ke} t^{\beta}_{eaij} \\
\mathcal{W}'_{iabj} & = & \langle ia||bj\rangle + \langle in||bf\rangle t_{afjn} + \mu^{\beta}_{ib} t^{\beta}_{aj} \\
\mathcal{D}^{\alpha} & = & \mu^{\alpha}_{mm} + \mu^{\alpha}_{me} t_{em} \\
\mathcal{D}^{\alpha\beta} & = & \mu^{\alpha}_{me} t^{\beta}_{em} \\
\mathcal{D}^{\alpha}_{ab} & = & \mu^{\alpha}_{ab} - \mu^{\alpha}_{mb} t_{am} \\
\mathcal{D}^{\alpha\beta}_{ab} & = & -\mu^{\alpha}_{mb} t^{\beta}_{am} \\
\mathcal{D}^{\alpha}_{ij} & = & \mu^{\alpha}_{ij} + \mu^{\alpha}_{ie} t_{ej} \\
\mathcal{D}^{\alpha\beta}_{ij} & = & \mu^{\alpha}_{ie} t^{\beta}_{ej} \\
\mathcal{D}^{\alpha}_{ai} & = & \mu^{\alpha}_{ai} + \mu^{\alpha}_{ae} t_{ei} - \mathcal{D}^{\alpha}_{mi} t_{am} + \mu^{\alpha}_{me} t_{eami} \\
\mathcal{D}^{\alpha\beta}_{ai} & = & \mathcal{D}^{\alpha}_{ae} t^{\beta}_{ei} - \mathcal{D}^{\alpha}_{mi} t^{\beta}_{am} + \mu^{\alpha}_{me} t^{\beta}_{eami} \\
\mathcal{F}^{\alpha}_{ia} & = & \mu^{\alpha}_{ia} + \langle mi||ea\rangle t^{\alpha}_{em} \\
\mathcal{F}^{\alpha}_{ab} & = & \mu^{\alpha}_{ab} - \mathcal{F}_{mb} t^{\alpha}_{am} - \mathcal{F}^{\alpha}_{mb} t_{am} + \langle am||be\rangle t^{\alpha}_{em} - \tfrac{1}{2} \langle km||be\rangle t^{\alpha}_{aekm} \\
\mathcal{F}^{\alpha}_{ij} & = & \mu^{\alpha}_{ij} + \mathcal{F}_{ie} t^{\alpha}_{ej} + \mathcal{F}^{\alpha}_{ie} t_{ej} + \langle im||je\rangle t^{\alpha}_{em} + \tfrac{1}{2} \langle in||ef\rangle t^{\alpha}_{efjn} \\
\mathcal{W}^{\alpha}_{abcd} & = & -P(ab) \mathcal{W}_{amcd} t^{\alpha}_{bm} + \tfrac{1}{2} \langle mn||cd\rangle t^{\alpha}_{abmn} \\
\mathcal{W}^{\alpha}_{ijkl} & = & P(kl) \mathcal{W}_{ijke} t^{\alpha}_{el} + \tfrac{1}{2} \langle ij||ef\rangle t^{\alpha}_{efkl} \\
\mathcal{W}^{\alpha}_{iabj} & = & \mathcal{W}_{aieb} t^{\alpha}_{ej} - \mathcal{W}_{nijb} t^{\alpha}_{an} + \langle in||bf\rangle t^{\alpha}_{afjn} \\
\mathcal{W}^{\alpha}_{abci} & = & -\mathcal{F}_{mc} t^{\alpha}_{abmi} - \mathcal{F}^{\alpha}_{mc} t_{abmi} + \mathcal{W}_{abce} t^{\alpha}_{ei} + P(ab) \mathcal{W}_{amce} t^{\alpha}_{ebmi} - P(ab) \mathcal{W}_{mbci} t^{\alpha}_{am} - \tfrac{1}{2} \mathcal{W}_{mnic} t^{\alpha}_{abmn} \\
\mathcal{W}^{\alpha}_{kaij} & = & \mathcal{F}_{ke} t^{\alpha}_{eaij} + \mathcal{F}^{\alpha}_{ke} t_{eaij} + \mathcal{W}_{mkij} t^{\alpha}_{am} + P(ij) \mathcal{W}_{kmie} t^{\alpha}_{eamj} + P(ij) \mathcal{W}_{kaej} t^{\alpha}_{ei} - \tfrac{1}{2} \mathcal{W}_{akef} t^{\alpha}_{efij} \\
\mathcal{G}_{ab} & = & -\tfrac{1}{2} t_{aemn} \lambda_{ebmn} + t^{\beta}_{an} \lambda^{\beta}_{bn} - \tfrac{1}{2} t^{\beta}_{aemn} \lambda^{\beta}_{ebmn} \\
\mathcal{G}_{ij} & = & \tfrac{1}{2} t_{efmj} \lambda_{efmi} + t^{\beta}_{fj} \lambda^{\beta}_{fi} + \tfrac{1}{2} t^{\beta}_{efmj} \lambda^{\beta}_{efmi} \\
\mathcal{G}^{\alpha}_{ab} & = & -\tfrac{1}{2} t_{aemn} \lambda^{\alpha}_{ebmn} \\
\mathcal{G}^{\alpha}_{ij} & = & \tfrac{1}{2} t_{efmj} \lambda^{\alpha}_{efmi} \\
\mathcal{G}_{ai} & = & \lambda^{\beta}_{em} t^{\beta}_{eami} - t^{\beta}_{am} \mathcal{G}^{\beta}_{mi} - t^{\beta}_{ei} \mathcal{G}^{\beta}_{ae} \\
\mathcal{G}^{\alpha} & = & \tfrac{1}{4} t^{\alpha}_{efmn} \lambda_{efmn} \\
\mathcal{G}^{\alpha\beta} & = & \tfrac{1}{4} \lambda^{\alpha}_{efmn} t^{\beta}_{efmn} \\
\bottomrule
\end{tabular}
\end{table}

%%%%%%%%%%%%%%%%%%%%%%%%%%%%%%%%%%%%%%%%%%%%%%%%%%%%%%%%%%%%%%%%%%%%%%%%%%%%%%%
% Sections 2-4: tables and figures generated by LRCC_paper_figures.ipynb (data: LRCC_paper_data.h5)
%%%%%%%%%%%%%%%%%%%%%%%%%%%%%%%%%%%%%%%%%%%%%%%%%%%%%%%%%%%%%%%%%%%%%%%%%%%%%%%
\clearpage
\section{Analytical Fit of the CO Dynamic Polarizability}

\begin{table}[H]
\singlespacing
\caption{Parameters of the sum-over-states fit, Eq.~(24) of the main text, of the diagonal polarizability components $\boldsymbol{\alpha_{uu}}$ of \ce{CO} (\textsc{QED--LRCCSD--1--SD}/aug-cc-pVDZ, $z$ along the bond) for the free molecule and for the polarized (pol.) and unpolarized (unpol.) cavity. Poles $p_k$ and $p_\mathrm{up}$ in $E_h$, all other quantities in atomic units; $\delta_\mathrm{max}$ is the largest relative residual over the computed points. In the polarized cavity, the mode acts along $y$. The fit is performed in the analysis notebook of the data repository (\protect\url{https://doi.org/10.5281/zenodo.25197488}).}
\label{tab:esi_fit}
\centering
\footnotesize
\setlength{\tabcolsep}{3.2pt}
\begin{tabular}{lllcrrrrrrrrrr}
\toprule
Cavity & $\omega_c$ & $\lambda$ & $\boldsymbol{u}$ & $p_1$ & $r_1$ & $p_2$ & $r_2$ & $p_\mathrm{up}$ & $r_\mathrm{up}$ & $c_0$ & $c_1$ & $c_2$ & $10^4\,\delta_\mathrm{max}$ \\
\midrule
none & -- & -- & xx & 0.32036 & 0.2588 & -- & -- & 0.4450 & 0.2968 & 7.687 & 9.794 & 58.59 & 2.9 \\
 & &  & yy & 0.32036 & 0.2588 & -- & -- & 0.4450 & 0.2968 & 7.687 & 9.794 & 58.59 & 2.9 \\
 & &  & zz & -- & -- & -- & -- & 0.4301 & 0.8054 & 11.859 & 14.117 & 190.58 & 4.3 \\
\addlinespace
pol. & 0.32 & 0.02 & xx & 0.32037 & 0.2587 & -- & -- & 0.4450 & 0.2961 & 7.688 & 9.800 & 58.58 & 2.9 \\
 & &  & yy & 0.31475 & 0.1535 & 0.32494 & 0.1075 & 0.4454 & 0.2914 & 7.665 & 9.736 & 58.04 & 2.8 \\
 & &  & zz & -- & -- & -- & -- & 0.4301 & 0.8002 & 11.891 & 13.984 & 193.02 & 4.5 \\
\addlinespace
pol. & 0.32 & 0.05 & xx & 0.32042 & 0.2577 & -- & -- & 0.4451 & 0.2924 & 7.695 & 9.838 & 58.57 & 2.9 \\
 & &  & yy & 0.30555 & 0.1994 & 0.33081 & 0.0720 & 0.4476 & 0.2707 & 7.526 & 9.532 & 53.39 & 2.2 \\
 & &  & zz & -- & -- & -- & -- & 0.4302 & 0.7859 & 11.966 & 13.766 & 198.17 & 4.8 \\
\addlinespace
pol. & 0.32 & 0.10 & xx & 0.32063 & 0.2541 & -- & -- & 0.4451 & 0.2778 & 7.726 & 9.987 & 58.76 & 2.8 \\
 & &  & yy & 0.28858 & 0.2584 & 0.33771 & 0.0357 & 0.4598 & 0.2419 & 6.958 & 8.715 & 35.98 & 0.9 \\
 & &  & zz & -- & -- & -- & -- & 0.4344 & 0.8414 & 11.553 & 15.945 & 162.28 & 2.5 \\
\addlinespace
pol. & 0.38 & 0.02 & xx & 0.32037 & 0.2587 & -- & -- & 0.4450 & 0.2962 & 7.688 & 9.800 & 58.58 & 2.9 \\
 & &  & yy & 0.32000 & 0.2626 & 0.37928 & 0.0051 & 0.4457 & 0.2894 & 7.641 & 9.806 & 56.60 & 2.3 \\
 & &  & zz & -- & -- & -- & -- & 0.4301 & 0.8008 & 11.887 & 13.994 & 192.79 & 4.4 \\
\addlinespace
pol. & 0.38 & 0.05 & xx & 0.32042 & 0.2578 & -- & -- & 0.4451 & 0.2929 & 7.693 & 9.831 & 58.57 & 2.9 \\
 & &  & yy & 0.31810 & 0.2817 & 0.37595 & 0.0239 & 0.4491 & 0.2547 & 7.451 & 9.523 & 50.53 & 2.0 \\
 & &  & zz & -- & -- & -- & -- & 0.4302 & 0.7876 & 11.958 & 13.767 & 197.78 & 4.7 \\
\addlinespace
pol. & 0.38 & 0.10 & xx & 0.32061 & 0.2546 & -- & -- & 0.4451 & 0.2796 & 7.721 & 9.965 & 58.75 & 2.8 \\
 & &  & yy & 0.31135 & 0.3363 & 0.36814 & 0.0405 & 0.4630 & 0.2062 & 6.798 & 8.493 & 32.24 & 1.4 \\
 & &  & zz & -- & -- & -- & -- & 0.4339 & 0.8377 & 11.582 & 15.785 & 164.92 & 2.6 \\
\addlinespace
unpol. & 0.32 & 0.02 & xx & 0.31476 & 0.1533 & 0.32495 & 0.1076 & 0.4454 & 0.2909 & 7.666 & 9.742 & 58.02 & 2.8 \\
 & &  & yy & 0.31476 & 0.1533 & 0.32495 & 0.1076 & 0.4454 & 0.2909 & 7.666 & 9.742 & 58.02 & 2.8 \\
 & &  & zz & -- & -- & -- & -- & 0.4300 & 0.7950 & 11.922 & 13.850 & 195.46 & 4.6 \\
\addlinespace
unpol. & 0.32 & 0.05 & xx & 0.30563 & 0.1980 & 0.33083 & 0.0720 & 0.4481 & 0.2702 & 7.518 & 9.568 & 52.74 & 2.2 \\
 & &  & yy & 0.30563 & 0.1980 & 0.33083 & 0.0720 & 0.4481 & 0.2702 & 7.518 & 9.568 & 52.74 & 2.2 \\
 & &  & zz & -- & -- & -- & -- & 0.4303 & 0.7681 & 12.061 & 13.504 & 204.54 & 5.1 \\
\addlinespace
unpol. & 0.32 & 0.10 & xx & 0.28902 & 0.2534 & 0.33777 & 0.0359 & 0.4652 & 0.2592 & 6.862 & 8.675 & 32.50 & 0.7 \\
 & &  & yy & 0.28902 & 0.2534 & 0.33777 & 0.0359 & 0.4652 & 0.2592 & 6.862 & 8.675 & 32.50 & 0.7 \\
 & &  & zz & -- & -- & -- & -- & 0.4379 & 0.8615 & 11.383 & 16.665 & 148.00 & 1.9 \\
\addlinespace
unpol. & 0.38 & 0.02 & xx & 0.32001 & 0.2625 & 0.37928 & 0.0051 & 0.4457 & 0.2890 & 7.642 & 9.812 & 56.57 & 2.3 \\
 & &  & yy & 0.32001 & 0.2625 & 0.37928 & 0.0051 & 0.4457 & 0.2890 & 7.642 & 9.812 & 56.57 & 2.3 \\
 & &  & zz & -- & -- & -- & -- & 0.4300 & 0.7961 & 11.915 & 13.872 & 195.00 & 4.6 \\
\addlinespace
unpol. & 0.38 & 0.05 & xx & 0.31818 & 0.2805 & 0.37598 & 0.0236 & 0.4494 & 0.2541 & 7.447 & 9.543 & 50.19 & 1.8 \\
 & &  & yy & 0.31818 & 0.2805 & 0.37598 & 0.0236 & 0.4494 & 0.2541 & 7.447 & 9.543 & 50.19 & 1.8 \\
 & &  & zz & -- & -- & -- & -- & 0.4302 & 0.7711 & 12.047 & 13.492 & 203.97 & 5.1 \\
\addlinespace
unpol. & 0.38 & 0.10 & xx & 0.31182 & 0.3303 & 0.36835 & 0.0396 & 0.4676 & 0.2218 & 6.721 & 8.449 & 29.69 & 1.1 \\
 & &  & yy & 0.31182 & 0.3303 & 0.36835 & 0.0396 & 0.4676 & 0.2218 & 6.721 & 8.449 & 29.69 & 1.1 \\
 & &  & zz & -- & -- & -- & -- & 0.4371 & 0.8570 & 11.417 & 16.503 & 151.04 & 2.0 \\
\bottomrule
\end{tabular}
\end{table}

\begin{table}[p]
\caption{Excitation energies $E_\mathrm{fit} = p_k$ and oscillator strengths of \ce{CO} (aug-cc-pVDZ) obtained from the fit of Table~\ref{tab:esi_fit}: directional oscillator strengths $f^{(x)}$ and $f^{(y)}$ ($f^{(z)} = 0$ for all states in the window) and isotropic oscillator strength $f_\mathrm{LR}$, compared with the \textsc{QED--EOM--CCSD--1--SD} oscillator strength $f_\mathrm{EOM}$ of the state at the same energy (degenerate partners summed) and its photonic weight $w_\mathrm{ph}$ (sum of the squared coefficients of the photonic excitations among the dominant amplitudes printed for the \textsc{EOM} state).}
\label{tab:esi_states}
\centering
\footnotesize
\begin{tabular}{lllrrrrrrc}
\toprule
Cavity & $\omega_c$ & $\lambda$ & $E_\mathrm{fit}$ ($E_h$) & $E$ (eV) & $f^{(x)}$ & $f^{(y)}$ & $f_\mathrm{LR}$ & $f_\mathrm{EOM}$ & $w_\mathrm{ph}$ \\
\midrule
none & -- & -- & 0.32036 & 8.717 & 0.2588 & 0.2588 & 0.1726 & 0.1755 & 0.00 \\
\addlinespace
pol. & 0.32 & 0.02 & 0.31475 & 8.565 & 0.0000 & 0.1535 & 0.0512 & 0.0520 & 0.55 \\
 & &  & 0.32037 & 8.718 & 0.2587 & 0.0000 & 0.0862 & 0.0877 & 0.00 \\
 & &  & 0.32494 & 8.842 & 0.0000 & 0.1075 & 0.0358 & 0.0365 & 0.42 \\
\addlinespace
pol. & 0.32 & 0.05 & 0.30555 & 8.314 & 0.0000 & 0.1994 & 0.0665 & 0.0674 & 0.61 \\
 & &  & 0.32042 & 8.719 & 0.2577 & 0.0000 & 0.0859 & 0.0874 & 0.00 \\
 & &  & 0.33081 & 9.002 & 0.0000 & 0.0720 & 0.0240 & 0.0245 & 0.35 \\
\addlinespace
pol. & 0.32 & 0.10 & 0.28858 & 7.853 & 0.0000 & 0.2584 & 0.0861 & 0.0868 & 0.68 \\
 & &  & 0.32063 & 8.725 & 0.2541 & 0.0000 & 0.0847 & 0.0862 & 0.00 \\
 & &  & 0.33771 & 9.189 & 0.0000 & 0.0357 & 0.0119 & 0.0124 & 0.24 \\
\addlinespace
pol. & 0.38 & 0.02 & 0.32000 & 8.708 & 0.0000 & 0.2626 & 0.0875 & 0.0890 & 0.00 \\
 & &  & 0.32037 & 8.718 & 0.2587 & 0.0000 & 0.0862 & 0.0877 & 0.00 \\
 & &  & 0.37928 & 10.321 & 0.0000 & 0.0051 & 0.0017 & 0.0017 & 0.98 \\
\addlinespace
pol. & 0.38 & 0.05 & 0.31810 & 8.656 & 0.0000 & 0.2817 & 0.0939 & 0.0955 & 0.05 \\
 & &  & 0.32042 & 8.719 & 0.2578 & 0.0000 & 0.0859 & 0.0874 & 0.00 \\
 & &  & 0.37595 & 10.230 & 0.0000 & 0.0239 & 0.0080 & 0.0080 & 0.90 \\
\addlinespace
pol. & 0.38 & 0.10 & 0.31135 & 8.472 & 0.0000 & 0.3363 & 0.1121 & 0.1136 & 0.20 \\
 & &  & 0.32061 & 8.724 & 0.2546 & 0.0000 & 0.0849 & 0.0863 & 0.00 \\
 & &  & 0.36814 & 10.017 & 0.0000 & 0.0405 & 0.0135 & 0.0133 & 0.68 \\
\addlinespace
unpol. & 0.32 & 0.02 & 0.31476 & 8.565 & 0.1533 & 0.1533 & 0.1022 & 0.1038 & 0.55 \\
 & &  & 0.32495 & 8.842 & 0.1076 & 0.1076 & 0.0717 & 0.0730 & 0.42 \\
\addlinespace
unpol. & 0.32 & 0.05 & 0.30563 & 8.317 & 0.1980 & 0.1980 & 0.1320 & 0.1339 & 0.61 \\
 & &  & 0.33083 & 9.002 & 0.0720 & 0.0720 & 0.0480 & 0.0491 & 0.35 \\
\addlinespace
unpol. & 0.32 & 0.10 & 0.28902 & 7.865 & 0.2534 & 0.2534 & 0.1689 & 0.1703 & 0.68 \\
 & &  & 0.33777 & 9.191 & 0.0359 & 0.0359 & 0.0239 & 0.0249 & 0.24 \\
\addlinespace
unpol. & 0.38 & 0.02 & 0.32001 & 8.708 & 0.2625 & 0.2625 & 0.1750 & 0.1780 & 0.00 \\
 & &  & 0.37928 & 10.321 & 0.0051 & 0.0051 & 0.0034 & 0.0034 & 0.98 \\
\addlinespace
unpol. & 0.38 & 0.05 & 0.31818 & 8.658 & 0.2805 & 0.2805 & 0.1870 & 0.1901 & 0.05 \\
 & &  & 0.37598 & 10.231 & 0.0236 & 0.0236 & 0.0158 & 0.0158 & 0.90 \\
\addlinespace
unpol. & 0.38 & 0.10 & 0.31182 & 8.485 & 0.3303 & 0.3303 & 0.2202 & 0.2231 & 0.19 \\
 & &  & 0.36835 & 10.023 & 0.0396 & 0.0396 & 0.0264 & 0.0260 & 0.69 \\
\bottomrule
\end{tabular}
\end{table}

\clearpage
\section{Static Polarizability of \ce{H2O} with the Dipole Self-Energy Only}

\begin{figure}[!ht]
  \centering
  \includegraphics[width=\textwidth]{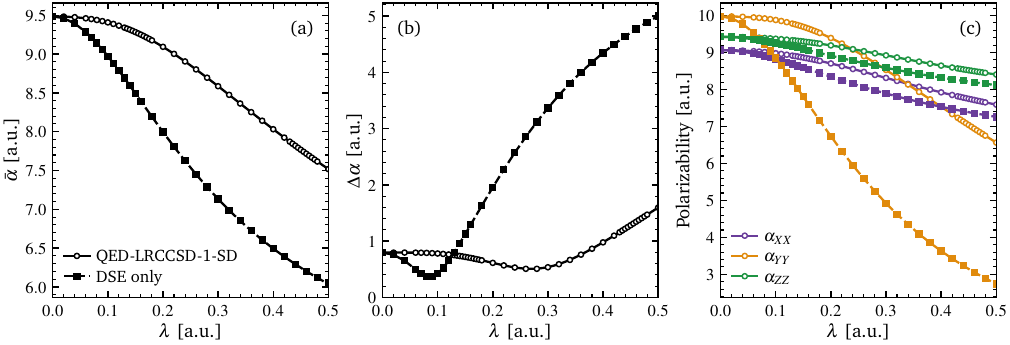}
  \caption{Static polarizability of \ce{H2O} (aug-cc-pVTZ, cavity polarized along $Y$, $\omega_c = 0.42\,E_h$) as a function of the coupling strength. (a) shows the mean polarizability, (b) the anisotropy, and (c) the diagonal components ($X$ perpendicular to the molecular plane, $Y$ in the plane perpendicular to the $C_2$ axis, $Z$ along the $C_2$ axis). Solid lines and open circles are full \textsc{QED--LRCCSD--1--SD} results, and dashed lines and filled squares use dipole self-energy only.}
  \label{fig:esi_h2o_dse}
\end{figure}

\clearpage
\section{Raman Activities for Further Cavity Settings}

\begin{figure}[p]
  \centering
  \includegraphics[width=\textwidth]{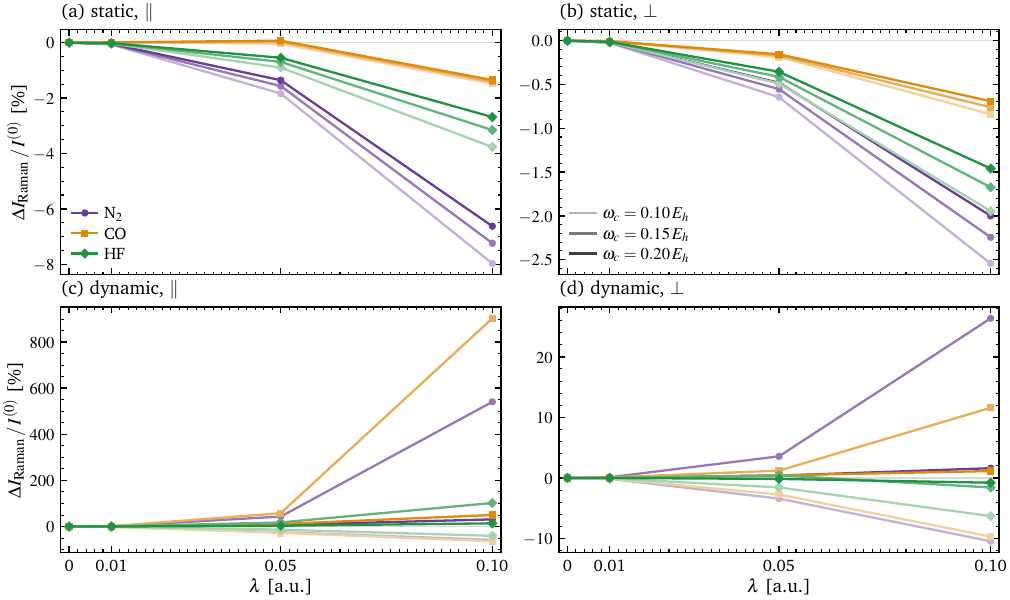}
  \caption{Change of the Raman activity of \ce{N2}, \ce{CO}, and \ce{HF} relative to the free molecule as a function of the coupling strength $\lambda$ for (a) static polarizabilities, cavity parallel to the bond; (b) static, perpendicular; (c) dynamic ($\omega_L = 0.1298\,E_h$), parallel; (d) dynamic, perpendicular. Light to dark colors represent $\omega_c = 0.10$, $0.15$, and $0.20\,E_h$. $\lambda = 0$ is the free molecule.}
  \label{fig:esi_raman_lambda}
\end{figure}

\begin{figure}[p]
  \centering
  \includegraphics[width=\textwidth]{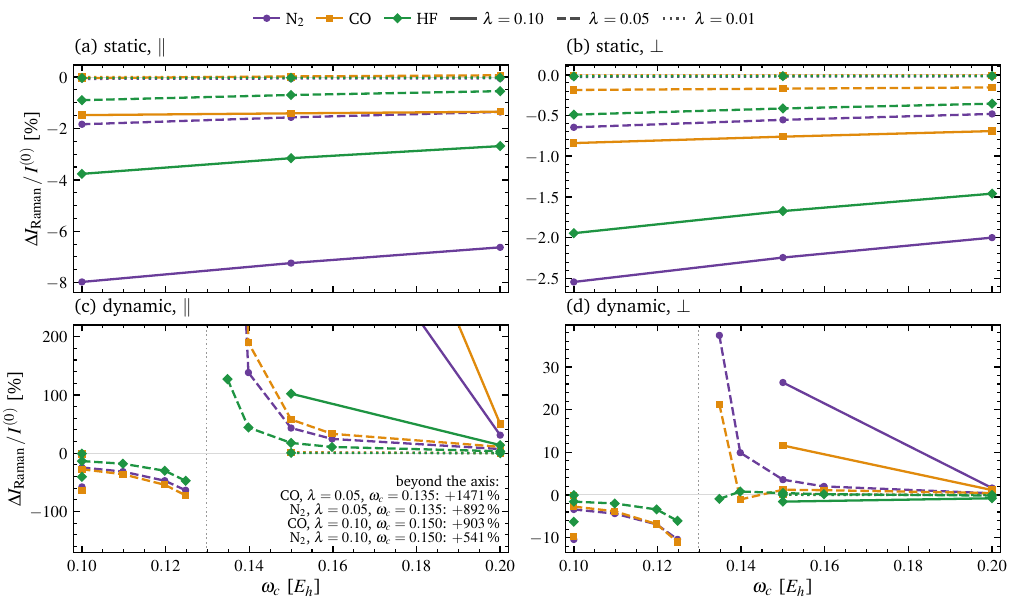}
  \caption{Change of the Raman activity of \ce{N2}, \ce{CO}, and \ce{HF} relative to the free molecule as a function of the cavity frequency $\omega_c$ for $\lambda = 0.10$ (solid), $0.05$ (dashed), and $0.01$~a.u.\ (dotted), with the same panels as in Fig.~\ref{fig:esi_raman_lambda}. The dotted vertical line in (c) and (d) marks $\omega_L$. Values beyond the axis in (c) are listed in the panel.}
  \label{fig:esi_raman_wc}
\end{figure}

\begin{figure}[p]
  \centering
  \includegraphics[width=\textwidth]{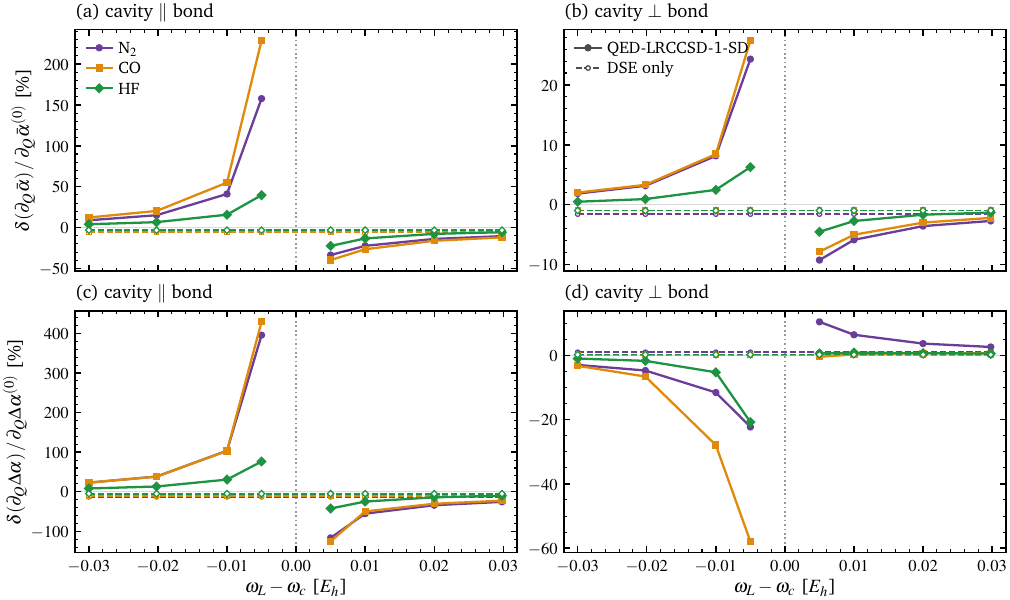}
  \caption{Relative change of the bond-length derivatives of (a, b) the mean polarizability and (c, d) the anisotropy of \ce{N2}, \ce{CO}, and \ce{HF} as a function of the cavity--laser detuning $\omega_L - \omega_c$ (dynamic, $\omega_L = 0.1298\,E_h$, $\lambda = 0.05$~a.u.), with the cavity polarized (a, c) parallel and (b, d) perpendicular to the bond. Solid lines and filled symbols are full \textsc{QED--LRCCSD--1--SD} results, not connected across $\omega_L = \omega_c$; dashed lines and open symbols are dipole self-energy only results.}
  \label{fig:esi_raman_derivatives}
\end{figure}

The Raman activities are calculated as in Table~4 of the main text, from seven-point finite differences (step 0.001~\AA) of the mean polarizability and the anisotropy at the \textsc{CCSD}/aug-cc-pVTZ equilibrium geometries of the free molecules, with \textsc{QED--LRCCSD--1--SD}/aug-cc-pVTZ static ($\omega = 0$) and dynamic ($\omega = \omega_L = 0.1298\,E_h$, 351.1~nm) polarizabilities and the cavity polarized parallel ($\parallel$) or perpendicular ($\perp$) to the bond.
In addition to the data presented in Table~4 ($\omega_c = 0.15\,E_h$, $\lambda = 0.05$~a.u.), the activities were also computed with $\omega_c = 0.10$, $0.15$, $0.20\,E_h$ and $\lambda = 0.01$, $0.05$, $0.10$~a.u.\ (Table~\ref{tab:esi_raman_grid}, Figs.~\ref{fig:esi_raman_lambda} and \ref{fig:esi_raman_wc}) and, for the dynamic activities at $\lambda = 0.05$~a.u., for $\omega_c = 0.10$--$0.16\,E_h$ with the full Hamiltonian and with the dipole self-energy only (Table~\ref{tab:esi_raman_detuning}, Fig.~9 of the main text, and Fig.~\ref{fig:esi_raman_derivatives}). All changes are given relative to the activity of the free molecule (Table~4 of the main text). The underlying polarizabilities, together with rotation and bond-length scans of the mean polarizability and the anisotropy for all nine combinations of $\omega_c$ and $\lambda$, are available in the data repository (\url{https://doi.org/10.5281/zenodo.25197488}).

\begin{table}[!ht]
\caption{Change of the Raman activity of \ce{N2}, \ce{CO}, and \ce{HF} relative to the free molecule, $\Delta I / I^{(0)}$ in \%, for static ($\omega = 0$) and dynamic ($\omega = \omega_L = 0.1298\,E_h$) polarizabilities, with the cavity polarized parallel ($\parallel$) or perpendicular ($\perp$) to the bond, as a function of the coupling strength $\lambda$ (a.u.) and the cavity frequency $\omega_c$ ($E_h$, column headers).}
\label{tab:esi_raman_grid}
\centering
\small
\setlength{\tabcolsep}{4pt}
\begin{tabular}{llcrrrrrrrrr}
\toprule
 & & & \multicolumn{3}{c}{\ce{N2}} & \multicolumn{3}{c}{\ce{CO}} & \multicolumn{3}{c}{\ce{HF}} \\
\cmidrule(lr){4-6} \cmidrule(lr){7-9} \cmidrule(lr){10-12}
$\omega$ & Cavity & $\lambda$ & 0.10 & 0.15 & 0.20 & 0.10 & 0.15 & 0.20 & 0.10 & 0.15 & 0.20 \\
\midrule
$0$ & $\parallel$ & 0.01 & $-0.07$ & $-0.06$ & $-0.05$ & $0.00$ & $0.01$ & $0.01$ & $-0.03$ & $-0.03$ & $-0.02$ \\
 &  & 0.05 & $-1.84$ & $-1.57$ & $-1.36$ & $-0.04$ & $0.03$ & $0.07$ & $-0.90$ & $-0.70$ & $-0.55$ \\
 &  & 0.10 & $-7.97$ & $-7.24$ & $-6.63$ & $-1.48$ & $-1.41$ & $-1.35$ & $-3.77$ & $-3.16$ & $-2.69$ \\
\addlinespace
$0$ & $\perp$ & 0.01 & $-0.03$ & $-0.02$ & $-0.02$ & $-0.01$ & $-0.01$ & $-0.01$ & $-0.02$ & $-0.02$ & $-0.01$ \\
 &  & 0.05 & $-0.65$ & $-0.55$ & $-0.48$ & $-0.19$ & $-0.17$ & $-0.16$ & $-0.49$ & $-0.41$ & $-0.36$ \\
 &  & 0.10 & $-2.54$ & $-2.24$ & $-2.00$ & $-0.84$ & $-0.76$ & $-0.69$ & $-1.95$ & $-1.67$ & $-1.46$ \\
\midrule
$\omega_L$ & $\parallel$ & 0.01 & $-1.22$ & $1.34$ & $0.29$ & $-1.39$ & $1.73$ & $0.43$ & $-0.59$ & $0.64$ & $0.14$ \\
 &  & 0.05 & $-24.35$ & $43.31$ & $7.28$ & $-27.47$ & $57.91$ & $11.03$ & $-13.37$ & $17.77$ & $3.49$ \\
 &  & 0.10 & $-57.68$ & $540.89$ & $31.04$ & $-63.65$ & $903.05$ & $50.18$ & $-40.43$ & $102.23$ & $13.96$ \\
\addlinespace
$\omega_L$ & $\perp$ & 0.01 & $-0.15$ & $0.13$ & $0.02$ & $-0.10$ & $0.10$ & $0.02$ & $-0.06$ & $0.02$ & $-0.01$ \\
 &  & 0.05 & $-3.40$ & $3.58$ & $0.39$ & $-2.73$ & $1.21$ & $0.44$ & $-1.56$ & $0.44$ & $-0.16$ \\
 &  & 0.10 & $-10.44$ & $26.35$ & $1.62$ & $-9.68$ & $11.59$ & $1.14$ & $-6.29$ & $-1.57$ & $-0.78$ \\
\bottomrule
\end{tabular}
\end{table}

\begin{table}[!ht]
\caption{Change of the dynamic Raman activity ($\omega_L = 0.1298\,E_h$) of \ce{N2}, \ce{CO}, and \ce{HF} relative to the free molecule, $\Delta I / I^{(0)}$ in \%, as a function of the cavity--laser detuning $\omega_L - \omega_c$ ($\lambda = 0.05$~a.u., \textsc{QED--LRCCSD--1--SD}/aug-cc-pVTZ), with the cavity polarized parallel or perpendicular to the bond. The last row contains dipole self-energy only, which does not depend on $\omega_c$ (identical for all eight cavity frequencies).}
\label{tab:esi_raman_detuning}
\centering
\small
\begin{tabular}{ccrrrrrr}
\toprule
 & & \multicolumn{3}{c}{Cavity $\parallel$} & \multicolumn{3}{c}{Cavity $\perp$} \\
\cmidrule(lr){3-5} \cmidrule(lr){6-8}
$\omega_L - \omega_c$ ($E_h$) & $\omega_c$ ($E_h$) & \ce{N2} & \ce{CO} & \ce{HF} & \ce{N2} & \ce{CO} & \ce{HF} \\
\midrule
$-0.030$ & 0.1598 & $24.60$ & $33.37$ & $10.79$ & $2.00$ & $1.11$ & $0.18$ \\
$-0.020$ & 0.1500 & $43.31$ & $57.91$ & $17.77$ & $3.58$ & $1.21$ & $0.44$ \\
$-0.010$ & 0.1398 & $138.44$ & $189.54$ & $44.23$ & $9.90$ & $-1.07$ & $0.81$ \\
$-0.005$ & 0.1348 & $891.81$ & $1471.35$ & $127.21$ & $37.39$ & $21.24$ & $-0.94$ \\
$0.005$ & 0.1248 & $-63.45$ & $-72.18$ & $-47.25$ & $-10.41$ & $-11.03$ & $-6.06$ \\
$0.010$ & 0.1198 & $-47.06$ & $-54.11$ & $-29.96$ & $-6.89$ & $-6.83$ & $-3.40$ \\
$0.020$ & 0.1098 & $-31.39$ & $-35.91$ & $-17.93$ & $-4.37$ & $-3.82$ & $-2.00$ \\
$0.030$ & 0.1000 & $-24.35$ & $-27.47$ & $-13.37$ & $-3.40$ & $-2.73$ & $-1.56$ \\
\midrule
\multicolumn{2}{l}{DSE only (all $\omega_c$)} & $-13.06$ & $-13.34$ & $-7.28$ & $-2.19$ & $-1.24$ & $-1.27$ \\
\bottomrule
\end{tabular}
\end{table}

